\documentclass[twocolumn,floats,floatfix,
               showpacs,prd,superscriptaddress,
               longbibliography,aps,
               nofootinbib]{revtex4-2}
               
\usepackage[utf8]{inputenc}

\usepackage{graphicx,epsfig}
\usepackage{epstopdf}
\usepackage{amssymb,amsmath,amsthm,amsfonts}
\usepackage{bm}

\usepackage[caption=false]{subfig}
\usepackage[usenames,dvipsnames]{xcolor}
\usepackage{url}
\usepackage[inline]{enumitem}
\usepackage{dsfont}
\usepackage{float}
\usepackage{placeins}
\usepackage[T1]{fontenc}
\usepackage{mathrsfs}
\usepackage{anyfontsize}
\usepackage{xspace}
\usepackage{tensor}

\usepackage[linktocpage,breaklinks]{hyperref}
\hypersetup{colorlinks=true,
            citecolor=NavyBlue,
            linkcolor=NavyBlue,
            urlcolor=NavyBlue}
            
\usepackage{orcidlink}

\begin{document}

\title{The Lorentzian quasi-Euclidean Kerr black hole}

\author{Francesco Carmelo Arturi\,\orcidlink{0009-0002-8252-6657}}
\affiliation{Dipartimento di Fisica, Università della Calabria, Arcavacata di Rende (CS), 87036, IT}

\author{Giuseppe Ficarra\,\orcidlink{0000-0003-4668-8587}}
\email{giuseppe.ficarra@unical.it}
\affiliation{Dipartimento di Fisica, Università della Calabria, Arcavacata di Rende (CS), 87036, IT}

\author{Sergio Servidio\,\orcidlink{0000-0001-8184-2151}}
\affiliation{Dipartimento di Fisica, Università della Calabria, Arcavacata di Rende (CS), 87036, IT}

\begin{abstract}
We present a new solution to the Einstein field equations, here denoted as the Lorentzian quasi-Euclidean Kerr (LEK) black hole. This model, generalizing previous works on the nonrotating
Lorentzian Euclidean Schwarzschild (LES) case, broadens the concept
of atemporality interior to the event horizon.
The metric describes a rotating black hole obtained by introducing
a signature change at the horizon: the exterior Lorentzian geometry
connects continuously to an interior region characterized by a
quasi-Euclidean structure and an imaginary time coordinate.
Features such as matter shells or impulsive gravitational waves, which would otherwise arise from distributional contributions in the curvature tensors due to metric discontinuities, cannot be entirely ruled out via Hadamard’s regularization scheme.
An analysis of geodesic dynamics reveals substantial departures
from the classical Kerr metric: while trajectories in the exterior
region coincide with standard Kerr geodesics, freely falling
zero-angular-momentum observers (ZAMOs) exhibit both radial and
angular velocities that vanish exactly at the horizon and become
imaginary in the inner region.
Since such observers cannot access the region inside the event horizon,
the interior of the Kerr black hole remains dynamically inaccessible,
thus avoiding the occurrence of the curvature singularity.
\end{abstract}
\date{{\today}}

\maketitle
\section{Introduction} 
\label{sec:Introduzione}
In recent years, the existence of black holes has transitioned from being a theoretical prediction of General Relativity (GR) to a well-established observational fact. 
Observations of stellar orbits and gravitational redshift around Sagittarius A* have provided precise evidence for a compact object of mass $4\times10^6\,M_\odot$, consistent with GR predictions \cite{GravityCollaboration2018}. The Event Horizon Telescope (EHT) has further confirmed this picture by imaging the black hole shadows of M87* in 2019 \cite{EHT2019I,EHT2019VI} and of Sagittarius A* in 2022 \cite{EHT2022SgrA}.
In parallel, the detection of gravitational waves by the LIGO and Virgo interferometers, starting from the GW150914 event, confirmed the coalescence of black hole binaries, with ringdown consistent with the Kerr solution \cite{Abbott2016,LIGOScientific:2018mvr,LIGOScientific:2020ibl,LIGOScientific:2021usb,KAGRA:2021vkt,LIGOScientific:2025hdt,LIGOScientific:2025yae,LIGOScientific:2025rid}. Despite the importance of such striking results, direct observations of such objects cannot probe the region inside the event horizon of black holes, where gravitational conditions become so extreme that the classical picture must be revised or extended~\cite{Penrose:1969pc}. In this context, the theoretical approach to modified models becomes essential for consistently describing the interior regions of black holes while maintaining full compatibility with external physical observations.

A central challenge for alternative formulations in GR concerns the prediction of curvature singularities in the interior of black holes \cite{Hawking:1970zqf}. These are regions where physical quantities diverge and the classical description ceases to be valid, representing a fundamental limitation of the theory. Several regular black hole models have been proposed to address this difficulty \cite{bueno2025regularblackholesoppenheimersnyder, Lan_2023, Murk_2023, soto2025modifiedgravityregularblack, Bambi2013}, removing singularities through modifications of the underlying gravitational framework. In this context, a spherically symmetric, singularity-free vacuum solution of the Einstein field equations has been demonstrated to exist \cite{KLINKHAMER_2013}, interpreted as a regularization of the Schwarzschild metric obtained by permitting a change in topology near the black hole center. However, solutions of this type typically require new physical ingredients -- e.g., quantum gravitational effects -- or additional assumptions, such as the introduction of nontrivial spacetime topologies, in order to maintain consistency. It is therefore of considerable interest to identify alternative mechanisms that are capable of eliminating singularities without violating the Einstein equations.

One viable method for the regularization of a spacetime singularity involves introducing a signature change across a null hypersurface. This idea is well established in the literature: several examples exist in quantum cosmology, where this mechanism has been invoked to address the initial Big Bang singularity \cite{3,4,5,6,7,8}, as well as in classical general relativity \cite{23, Ellis:1991sp}, where it has been shown that the field equations remain well defined across such transitions \cite{20,21, Horowitz1990}. Implementing a change in metric signature involves treating the transition as a junction between two distinct spacetime domains. The consistency of the resulting configuration is enforced by the Darmois–Israel conditions applied to the intervening hypersurface \cite{Israel1966, Barrabes_1989, PhysRevD.43.1129, Barrab_s_1998, Poisson_2004, Poisson2002, doi:10.1142/5454}. Depending on the nature of this hypersurface, distributional contributions may appear in the curvature tensors, which are usually interpreted as thin shells of matter and/or impulsive gravitational waves \cite{doi:10.1142/5454, Poisson2002}. This mechanism allows the ``gluing'' of an interior region -- for instance, of Euclidean signature -- to an exterior Lorentzian part. Such a construction may be achieved by modeling the transition in the time component of the metric $g_{tt}$ as a discontinuity and, provided the dynamics of the interfacial matter layer are appropriately incorporated, the Einstein equations remain valid.

A signature-changing metric has recently been analyzed within classical GR, leading to the construction of the Lorentzian–Euclidean Schwarzschild (LES) black hole metric \cite{Capozziello_2024, Bartolo_2025}. In this model, the metric transitions at the event horizon from Lorentzian to Euclidean, acquiring an ultra-hyperbolic signature $(--++)$. What distinguishes this proposal from a conventional Wick rotation is the dynamical interpretation assigned to the transition: it provides a mechanism that prevents the emergence of the singularity at $r=0$, an effect termed {\it atemporality}~\cite{Bianchi_2023}. However, imposing a signature change on the $r = 2M$ hypersurface generically introduces distributional terms in the Riemann and Weyl tensors. These potentially problematic contributions are eliminated through Hadamard regularization \cite{Blanchet_2000, blanchet2024postnewtoniantheorygravitationalwaves, Poisson_Will_2014}. The absence of such terms is significant, as it guarantees that the solution remains a vacuum spacetime, free of matter shells or impulsive gravitational waves.

The physical implications of the LES model follow from the regularized geometric analysis. Freely falling observers experience a vanishing radial velocity at $r = 2M$, which becomes imaginary inside the horizon. At the same time, the proper time needed to reach the horizon diverges, effectively preventing access to the $r=0$ singularity. The regularity of the spacetime is further supported by the behavior of the regularized Kretschmann invariant $\mathcal{K}$, which remains finite along the entire infalling trajectory and peaks at the horizon. This indicates that no new curvature singularity develops at the transition surface. While still a purely theoretical construction, the model points to possible observable consequences, such as the accumulation of matter near the horizon, which could in principle constitute a detectable signature.

Although the LES metric offers a consistent way to circumvent the singularity at $r = 0$ in a static black hole, realistic astrophysical black holes rotate and are described by the Kerr solution \cite{kerr}. In the presence of angular momentum, the event horizon $r_+$ becomes distorted and the singularity takes the form of a curvature ring located at $r = 0$ and $\theta = \pi/2$. This structure becomes manifest when the metric is expressed in Kerr–Schild coordinates ~\cite{Ferrari2021,Chrusciel:2019xuf}.
In this work, we generalize the approach introduced in \cite{Capozziello_2024} to the rotating case and propose a new metric, which we refer to as the Lorentzian quasi-Euclidean Kerr (LEK) black hole. Notably, the quasi-Euclidean formulation of the Kerr metric admits a signature change ~\cite{witten2022notecomplexspacetimemetrics}. Our main objective is to show that a similar atemporality mechanism operates in the rotating case, rendering the curvature singularity dynamically inaccessible as well.

In our solution, the metric undergoes a signature change at the event horizon hypersurface $\mathcal{S}: r = r_{+}$, where it becomes degenerate but remains well defined. Although working with a degenerate metric introduces certain technical subtleties, such metrics have been extensively studied in the context of extensions of general relativity \cite{71guenther2017skyrmion,Horowitz1990,KLINKHAMER_2013,Klinkhamer_2019,66,67,68,69}. However, for $r < r_{+}$ the metric no longer possesses a definite signature - unlike in the static case - as it becomes imaginary. This behavior stems from the fact that only the time coordinate is analytically continued, while the rotation parameter remains unchanged; consequently, the resulting interior does not correspond to a Euclidean Kerr metric of the kind discussed in Refs.~\cite{valtancoli2023euclideanblackholesspin,Ma_2003,Krasnov_2025}. As in the static scenario, the transition at the horizon introduces distributional contributions to the Riemann and Weyl tensors. However, unlike the LES construction, our analysis shows that Hadamard regularization eliminates only a part of these contributions. In particular, terms involving higher-order derivatives and nonlinear combinations of derivatives of the signature-changing function remain ill-defined. Although the LEK metric reproduces the classical Kerr metric for $r>r_+$, where $R_{\mu\nu}=0$, the presence of distributional sources localized at the event horizon cannot be excluded.

Finally, we complement our study with a numerical integration of the geodesic equations of both massive and massless particles that reveals two key features. First, within the Lorentzian region, geodesics behave exactly as in the classical Kerr metric. Second, for zero-angular-momentum observers (ZAMOs) on radially infalling trajectories, both the radial and angular velocities vanish at the signature-change surface $\mathcal{S}$ and become imaginary for $r < r_{+}$. Although these observers reach $\mathcal{S}$ in a finite proper time, they cannot proceed into the quasi-Euclidean interior, as real-valued geodesics terminate precisely at the horizon.

The structure of this work is as follows. In Sec.~\ref{sec:metrica di lqek}, we formally introduce the metric of the LEK black hole, defining the signature transition at the outer horizon. Using the Hadamard regularization scheme, Sec.~\ref{sec:regolarizzazione} addresses the distributional contributions and examines several physical consequences of the regularized geometry in terms of the associated velocities. In Sec.~\ref{sec:risultati}, we investigate geodesic motion and the behavior of the Kretschmann invariant \(\mathcal{K}\). Finally, Sec.~\ref{sec:conclusione} is devoted to a discussion and concluding remarks.

\section{The LEK metric}\label{sec:metrica di lqek}
In this section, we introduce a metric describing a stationary, rotating black hole that admits a signature change. In the exterior region ($r > r_{+}$), which we denote as the Lorentzian region, the metric retains the standard Lorentzian signature $(-+++)$; it becomes degenerate on the event horizon and assumes a quasi-Euclidean structure in the interior region ($r <r_{+}$)~\cite{witten2022notecomplexspacetimemetrics, PhysRevD.15.2752}, hereafter referred to as the quasi-Euclidean region. Throughout this work we adopt geometric units, setting \(G = c = 1\).

In the standard formulation of the Kerr metric~\cite{kerr,Teukolsky:2014vca} in Boyer–Lindquist coordinates $\{t, r, \theta, \varphi\}$ \cite{Boyer:1966qh}, the line element takes the familiar form  
\begin{equation}
\begin{split}
ds^2 &=
-\left(1 - \frac{2Mr}{\rho^2}\right) dt^2
+ \frac{\rho^2}{\Delta} dr^2
+ \rho^2 d\theta^2\\
&\quad - \frac{4Mra\sin^2\theta}{\rho^2} dt\, d\varphi
+ \Sigma \sin^2\theta \, d\varphi^2,
\end{split}
\label{eq:metrica di kerr classica (BL)}
\end{equation}
where
\begin{align*}
&\Delta(r) \equiv r^2 - 2Mr + a^2,\\[4pt]
&\rho^2(r,\theta) \equiv r^2 + a^2 \cos^2\theta,\\[4pt]
&\Sigma(r,\theta) \equiv r^2 + a^2 + \dfrac{2Mra^2}{\rho^2}\sin^2\theta,
\end{align*}
with $M$ denoting the black hole mass and $a = J/M$ the rotation parameter. The roots of $\Delta(r)=0$, for $a^2 \le M^2$, define the horizon radii at 
\begin{equation*}
    r_{\pm} \equiv M \pm \sqrt{M^2 - a^2}.
\end{equation*}
To implement a signature change in the Kerr geometry across the hypersurface $\mathcal{S}: r = r_{+}$, we introduce the function:
\begin{equation}
\tilde{\varepsilon}(r) = \text{sign}(r - r_{+}) \, .
\label{eq:epsilon discontinua}
\end{equation}
This definition allows us to decompose the spacetime manifold $\mathscr{M}$ into two regions, $\mathscr{M}_{+}$ (Lorentzian) and $\mathscr{M}_{-}$ (quasi-Euclidean).  
The function $\tilde{\varepsilon}(r)$ may also be expressed in terms of the Heaviside function as  
\begin{equation*}
    \tilde{\varepsilon}(r) = 2\Theta(r - r_{+}) - 1\,,
\label{eq:epsilon_theta}
\end{equation*}
where $\Theta$ is normalized such that $\Theta(0)=1/2$.

In contrast to models that extend the transformation to the rotation parameter $a$ \cite{valtancoli2023euclideanblackholesspin, Ma_2003, Krasnov_2025}, we adopt a Wick rotation limited to the time coordinate \cite{Das2019FieldTheory} 
\begin{equation*}
t \;\longrightarrow\; \sqrt{\tilde{\varepsilon}}\, t =
\begin{cases}
t, & r > r_{+},\\[4pt]
0, & r = r_{+},\\[4pt]
i t, & r < r_{+},
\end{cases}
\end{equation*}
which operates exclusively to the metric components $g_{t\nu}$. Applying this substitution, we obtain the LEK metric in Boyer–Lindquist (BL) coordinates:
\begin{equation}
\begin{split}
(ds)_{\text{BL}}^2 &= 
-\tilde{\varepsilon}\left(1 - \frac{2Mr}{\rho^2}\right) dt^2
+ \frac{\rho^2}{\Delta} dr^2
+ \rho^2 d\theta^2
\\
&\quad - \sqrt{\tilde{\varepsilon}}\, \frac{4Mra\sin^2\theta}{\rho^2} \, dt\, d\varphi
+ \Sigma \sin^2\theta\, d\varphi^2.
\end{split}
\label{eq:metrica di lqek (BL)}
\end{equation}
It is worth noting that, for $r<r_+$, the metric acquires a purely imaginary off-diagonal component:
\begin{equation*}
    g_{t\varphi}(r<r_+)
    =-i\frac{2Mra\sin^2\theta}{\rho^2}.
\end{equation*}
Therefore, keeping the rotation parameter real, certain off-diagonal components of the metric become imaginary inside the event horizon. Consequently, the metric $g_{\mu\nu}(r<r_+)$ cannot be assigned a signature in the usual sense, since it no longer defines a real bilinear form. Hence, in the rotating case, the term \textit{signature change} must be understood in a generalized sense, as a transition from a real Lorentzian metric to a complex metric, rather than as a transition between two distinct real metric signatures.

It is straightforward to verify that, by sending the rotation parameter to zero, $a \rightarrow 0$, the metric in Eq.~\eqref{eq:metrica di lqek (BL)} reduces to the Lorentzian--Euclidean Schwarzschild form introduced in \cite{Capozziello_2024}:
\begin{equation*}
ds^2 = -\varepsilon(r)\, f(r)\, dt^2
+ \frac{dr^2}{f(r)}
+ r^2 d\theta^2
+ r^2 \sin^2\theta\, d\varphi^2 ,
\label{eq:metrica di capozziello}
\end{equation*}
where the signature-changing function is $\varepsilon(r) = \text{sign}(r - 2M)$ and $f(r) = 1 - 2M/r$.

An immediate consequence of introducing $\tilde{\varepsilon}$ into the Kerr metric appears by computing the determinant of the metric tensor, 
\begin{equation*}
\det g_{\mu\nu} = -\tilde{\varepsilon}\, (\rho^2 \sin\theta)^2,
\end{equation*}
which vanishes at $r = r_{+}$. 
The above confirms the degeneracy of the metric tensor on the signature-change hypersurface separating the exterior and interior regions, a natural feature of models admitting a change of signature \cite{21, Hellaby_1997}. This additional pathology arises alongside the coordinate singularity that characterizes the Kerr metric in Boyer-Lindquist coordinates at the event horizon. To remove the latter, one may introduce a regular coordinate system that avoids divergences in the metric components at the horizon. In the present model, the most suitable choice turns out to be the Doran coordinate system $\{\mathscr{T}, r, \theta, \Phi\}$ \cite{Doran_2000, finch2013painlevegullstrandtypecoordinatesfivedimensionalmyersperry}, which is a set of coordinates constructed around ZAMOs who fall radially into the black hole starting from rest at infinity \cite{Ferrari2021} \footnote{We also examined the Natário coordinate system \cite{Nat_rio_2009}, which proved to be unsuitable for the purpose of our work. Limitations associated with this choice are discussed in Appendix~\ref{sec:appendice}.}. This choice is convenient because the time coordinate $\mathscr{T}$ is constructed to match the proper time of ZAMO observers in the Lorentzian region, while the angular coordinate $\Phi$ ensures their four-velocity remains purely radial—a feature not present in Boyer-Lindquist coordinates.

Before  constructing the metric in Eq.~\eqref{eq:metrica di lqek (BL)} in a regular coordinate system, we must define the four-velocity of such observers. We assume that, in the spacetime manifold $\mathscr{M}$, there exists a family of fundamental worldlines with tangent vector
\begin{equation}
u^\mu = \frac{dx^\mu}{d\sigma} \equiv \dot{x}^\mu \,,
\label{eq:quadrivelocità}
\end{equation}
which, according to the prescription of Refs.~\cite{23,Ellis:1991sp}, satisfies the normalization condition
\begin{equation}
g_{\mu\nu} u^\mu u^\nu = -\tilde{\varepsilon}\,.
\label{eq:norma quadrivelocità}
\end{equation}
Here, $\sigma$ is an affine parameter along the worldlines, which coincides with the proper time $\tau = \int \sqrt{-ds^2}$ in the Lorentzian region and is constructed so as to remain continuous across $\mathcal{S}$.
We are now in a position to construct the coordinate transformation. To this end, we employ the $3+1$ ADM formalism \cite{Arnowitt:1962hi}, which allows us to write a generic line element as \cite{Corichi:1991qqo,gourgoulhon200731formalismbasesnumerical,Misner:1973prb}
\begin{equation*}
    ds^{2} = -N^{2} dt^{2} + h_{ij}\,(dx^i - v^i\, dt)(dx^j - v^j\, dt)\,.
\end{equation*}
In this expression, $N$ is the lapse function, $v^i$ is the flow (or shift) vector (often written as $N^i = -v^i$), and $h_{ij}$ is the induced three-dimensional metric.
In our construction we look for a particular form of the shift vector. In the classical case, in order to derive Doran coordinates, one identifies a unit-lapse frame, i.e., with $N=1$ \cite{baines2021unitlapseformsvariousspacetimes}. To implement the signature change within the coordinate transformation, we adopt an approach based on the analytic continuation of the lapse along a curve in the complex plane \cite{Rechenberger:2012dt,Saueressig:2025ypi,Baldazzi:2018mtl,Banerjee:2024tap}
\begin{equation*}
    N \;\longrightarrow\; \sqrt{\tilde{\varepsilon}}\, N.
\end{equation*}
Imposing $N=1$, the resulting line element takes the form
\begin{equation*}
    ds^{2} = -\tilde{\varepsilon}\, dt^{2} + h_{ij}\,(dx^{i} - v^{i} dt)(dx^{j} - v^{j} dt)\,.
\end{equation*}
We now focus on the transformation involving the time coordinate, which we take to be of the form
\begin{equation*}
    d\mathscr{T} = dt + \mathscr{T}_r\, dr + \mathscr{T}_\theta\, d\theta \, .
\end{equation*}
Following the procedure outlined in \cite{Baines:2020egv}, we solve the equation
\begin{equation*}
    -{\frac{1}{\tilde{\varepsilon}}} = (g^{tt})_{\text{BL}} (1 + v^i \mathscr{T}_i)^2 + h^{ij}\mathscr{T}_i \mathscr{T}_j \,,
\end{equation*}
whose solutions are
\begin{equation*}
    \mathscr{T}_\theta = 0
    \qquad \text{and} \qquad
    \mathscr{T}_r =  \frac{1}{\sqrt{\tilde{\varepsilon}}}\, \frac{\sqrt{2Mr(r^2 + a^2)}}{\Delta}\,.
\end{equation*}
In the limit $a \rightarrow 0$ we recover the Gullstrand–Painlevé coordinate transformation discussed in \cite{Capozziello_2024}.

Unlike the static case, however, if one were to stop at this form of the metric -- commonly referred to as the BL-rain metric~\cite{Baines:2020dqm, Baines:2020egv} -- the geometry would remain singular at the horizon. For this reason, we must further introduce a corotating angular coordinate system adapted to the ZAMO observers, of the form $d\Phi = d\varphi + \Phi_r\, dr$. The objective is therefore to achieve $v^\theta = 0$ and $v^\Phi = 0$. Since the first condition, $v^\theta = 0$, is automatically satisfied, we start from the new flow vector
\begin{equation*}
\begin{split}
(v^i)_{\text{BL-rain}} =
\left(
-\sqrt{\tilde{\varepsilon}}\,\frac{\sqrt{2Mr(r^2 + a^2)}}{\rho^2},\,
0,\,
\sqrt{\tilde{\varepsilon}}\,\frac{2Mra}{\rho^2 \Delta}
\right)
\end{split}
\end{equation*}
and impose the condition $v^\Phi=0$, obtaining:
\begin{equation*}
\begin{split}
\Phi_r
= -\left( \frac{v^\varphi}{v^r} \right)_{\text{BL-rain}}
= \frac{a\sqrt{2Mr}}{\Delta \sqrt{r^2 + a^2}}\,.
\end{split}
\end{equation*}
Combining the two transformations
\begin{equation*}
\begin{cases}
    d\mathscr{T} = dt +
    \mathscr{T}_r\, dr, \\[4pt]
    d\Phi = d\varphi + \dfrac{a}{r^2 + a^2}\,\sqrt{\tilde{\varepsilon}}\mathscr{T}_r\, dr,
\end{cases}
\end{equation*}
and substituting them into the metric in Eq.~\eqref{eq:metrica di lqek (BL)}, all singular terms (those proportional to $\Delta^{-1}$) cancel out and the resulting line element
\begin{equation}
\begin{split}
&(ds^{2})_{\text{Doran}} =
-\tilde{\varepsilon}\, d\mathscr{T}^{2}
+ \rho^{2}\, d\theta^{2}
+ (r^{2}+a^{2})\sin^{2}\theta\, d\Phi^{2}
\\
&\quad
+ \left[
\frac{\rho\, dr}{\sqrt{r^{2}+a^{2}}}
+ \frac{\sqrt{2Mr}}{\rho}\, \big( \sqrt{\tilde{\varepsilon}}\, d\mathscr{T} - a\sin^{2}\theta\, d\Phi \big)
\right]^{2}
\end{split}
\label{eq:Doran}
\end{equation}
is the Lorentzian–quasi-Euclidean Kerr metric expressed in Doran coordinates.

The degenerate character of the metric induced by the signature change at the event horizon can be analyzed via the definition of the discontinuity of any tensorial quantity $\mathscr{F}$ across the hypersurface $\mathcal{S}$ \cite{Poisson_2004}
\begin{equation*}
    [\mathscr{F}] \equiv \mathscr{F}(\mathscr{M_+})\big|_{\mathcal{S}} - \mathscr{F}(\mathscr{M_-})\big|_{\mathcal{S}}\;,
\end{equation*}
where $\mathscr{F}(\mathscr{M}_{\pm})\big|_{\mathcal{S}}$ denotes the value of $\mathscr{F}$ computed in the region $\mathscr{M}_{\pm}$ and evaluated on $\mathcal{S}$.
If $[\mathscr{F}]=0$, this implies that $\mathscr{F}$ is continuous across the signature--changing hypersurface. Conversely, if $[\mathscr{F}]\neq 0$, then $\mathscr{F}$ is discontinuous, and $[\mathscr{F}]$ quantifies the jump across $\mathcal{S}$.

From the metric in Doran coordinates in Eq.~\eqref{eq:Doran}, it follows that, due to the dependence on the function $\tilde{\varepsilon}(r)$, both the metric tensor and its first derivatives are discontinuous across the signature-change surface
\begin{equation*}
    [g_{\mu\nu}] \neq 0\quad \text{and}
    \quad
    [\partial_\gamma g_{\mu\nu}] \neq 0.
\label{eq:discontinuità tensore metrico}
\end{equation*}
These discontinuities implicate the presence of Dirac delta-type distributional contributions in the Riemann tensor, which propagate to the Ricci and Weyl tensors \cite{Poisson_2004}. Physically, such terms may be interpreted as a thin shell of matter located at the horizon or as an impulsive gravitational wave \cite{Poisson2002, Israel1966, Barrabes_1989} (see also the Penrose ``cut-and-paste'' method \cite{Penrose:1972xrn}). Nevertheless, the hypersurface $\mathcal{S}$ possesses a well-defined intrinsic geometry, because the induced two-metric $\sigma_{\mu\nu}$ (with $\mu,\nu = \theta, \Phi$) is continuous on $\mathcal{S}$; in fact,
\begin{equation*}
[\sigma_{\mu\nu}]=[\rho^2d\theta^2+\Sigma \sin^2\theta d\Phi^2]=0\,.
\end{equation*}
Since these distributional contributions in the tensor quantities are ill defined, they must be regularized by means of the scheme outlined in Sec.~\ref{sec:regolarizzazione}.

\section{Hadamard regularization}
\label{sec:regolarizzazione}
As discussed in Sec.~\ref{sec:metrica di lqek}, the metric tensor $g_{\mu\nu}$ and its first derivatives $\partial_\gamma g_{\mu\nu}$, associated with the line element in Eq.~\eqref{eq:Doran}, exhibit jump discontinuities across the signature-change surface. Since the hypersurface $\mathcal{S}$ is null \cite{Barrabes_1989, PhysRevD.43.1129, doi:10.1142/5454, Poisson2002, Poisson_2004}, one expects distributional (Dirac delta–like) terms to appear both in the Ricci tensor and in the Weyl tensor. In certain cosmological models, such as FRW spacetimes with signature change \cite{23, Ellis:1991sp}, the formation of surface layers of matter may be avoided by imposing suitable junction conditions that make use of matter fields. However, this approach is not applicable to the present model, because in our solution the hypersurface $\mathcal{S}$ is null.

Here we begin by introducing a continuous approximation of the signature--changing function appearing in Eq.~\eqref{eq:metrica di lqek (BL)}. This will allow us to apply the Hadamard regularization scheme and to regularize all curvature tensors.   Finally, by employing the continuous (regularized) function, we analyze the behavior of both the radial and angular velocities of a freely falling ZAMO observer confined to the equatorial plane.

\subsection{Regularization of Distributional Curvature Terms}
\begin{figure}[ht!]
	\centering
    \includegraphics[width=.99\columnwidth]{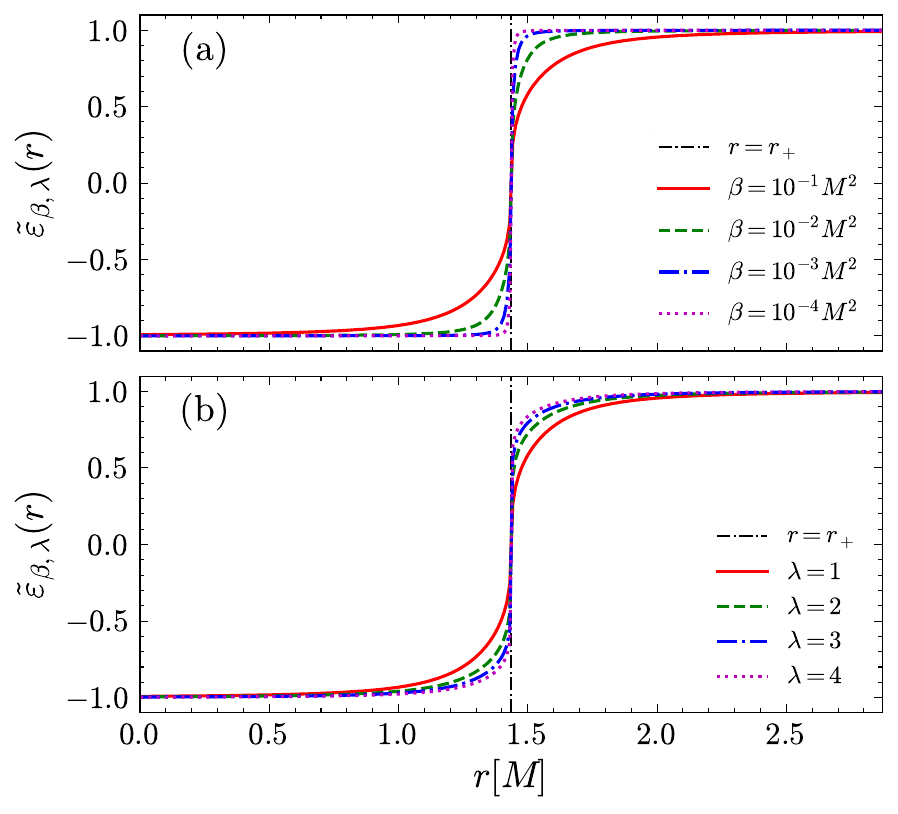}
	\caption{\textit{Top}: behavior of Eq.~\eqref{eq:epsilon_smooth} as a function of $\beta$ for a black hole of mass $M = 1$, spin $a = 0.9M$ and $\lambda = 1$. The profile sharpens around $r = r_+$ as $\beta$ is reduced. \textit{Bottom}: same as top panel but as a function of $\lambda$ and for $\beta = 0.1M^2$. Increasing $\lambda$ results in a steeper transition near $r = r_+$.}
	\label{fig:epsilon1}
\end{figure}

We adopt the regularization scheme which operates independently of the presence of matter fields, and thereby eliminating one part of the ill-defined distributional contributions in the Riemann and Weyl tensors. To regularize such terms, which involve $\tilde{\varepsilon}$, $\tilde{\varepsilon}'$, and $\tilde{\varepsilon}''$, we introduce a continuous approximation of the function $\tilde{\varepsilon}(r)$ in Eq.~\eqref{eq:epsilon discontinua}:
\begin{equation}
    \tilde{\varepsilon}_{\beta,\lambda}(r) =
    \frac{(r - r_+)^{\frac{1}{2\lambda + 1}}}{
    \left[(r - r_+)^{2} + \beta \right]^{\frac{1}{2(2\lambda + 1)}}} \,.
\label{eq:epsilon_smooth}
\end{equation}
Here $\beta$ is a small positive quantity (with dimensions of length squared) and $\lambda$ is a positive integer. This expression represents a natural generalization of the regularization function proposed in \cite{Capozziello_2024}: as $a\rightarrow0$, our $\tilde{\varepsilon}_{\beta,\lambda}(r)$ reduces precisely to the form employed in their analysis.

The parameters $\beta$ and $\lambda$ control different aspects of the continuous approximating function in Eq.~\eqref{eq:epsilon_smooth} near $r = r_{+}$, as illustrated in Fig.~\ref{fig:epsilon1}. The parameter $\beta$, which appears in the denominator, sets the width of the transition region. Smaller values of $\beta$ confine the jump to an increasingly narrow neighborhood of the horizon, as shown in panel (a). The exponent $\lambda$, depicted in panel (b), governs the steepness with which the function approaches its asymptotic values $\pm 1$, with larger $\lambda$ producing a sharper transition. Together, these parameters allow for a flexible regularization of the signature change, thereby enabling the application of the regularization scheme.

Once the approximation in Eq.~\eqref{eq:epsilon_smooth} is introduced, one may apply the Hadamard regularization scheme. The method consists in discarding—in the distributional sense—all terms of the form $\delta(x)/|x|^{n}$ \cite{Blanchet_2000, blanchet2024postnewtoniantheorygravitationalwaves, Poisson_Will_2014}. 
\begin{equation*}
    \int dr\,\frac{2\delta(r-r_+)}{\tilde{\varepsilon}(r)}.
\end{equation*}

To preserve the distributional character of the curvature tensors, the approximation in Eq.~\eqref{eq:epsilon_smooth} is not applied to the derivatives of the function $\tilde{\varepsilon}$. This procedure gives rise to three distinct types of contributions. To illustrate the regularization procedure in detail, we consider the Riemann tensor component $R^r_{r\mathcal{T}r}$, obtained from the metric expressed in Doran coordinates in Eq.~\eqref{eq:Doran}:
\begin{align*}
    R^r_{r\mathcal{T}r}&=\frac{\sqrt{\frac{Mr}{r^2+a^2}}}{\sqrt{2} \rho^6}\Bigg\{4Mr(3a^2\cos^2\theta-r^2)\frac{\tilde{\varepsilon}}{\sqrt{\tilde{\varepsilon}}}
    \\&
    +[3M(r^4-a^4\cos^2\theta)-a^2(r-2M)\rho^2\sin^2\theta]\frac{\tilde{\varepsilon}'}{\sqrt{\tilde{\varepsilon}}}
    \\&
    -\frac{\Delta\rho^4-M^2r^2a^2\sin^2\theta}{2}\frac{(\tilde\varepsilon')^2}{\tilde\varepsilon \sqrt{\tilde\varepsilon}}
    \\&
    +\rho^2[(r^2+a^2)\rho^2-Mr(\rho^2+r^2+a^2)]\frac{\tilde\varepsilon''}{\sqrt{\tilde\varepsilon}}
    \Bigg\}.
\end{align*}
The term linear in $\tilde{\varepsilon}'$ leads to the following integral upon introducing $x:=r-r_+$:
\begin{align*}
    \int dx \frac{\tilde\varepsilon'}{\sqrt{\tilde\varepsilon}}
    &=\int dx \,2\delta(x)\frac{(x^2+\beta)^{\frac{1}{4(2\lambda+1)}}}{x^{\frac{1}{2(2\lambda+1)}}}\\&
    =2\int dx \left(\frac{\delta(x)}{x^q x^{\frac{1}{2(2\lambda+1)}}}\right)\left[x^q(x^2+\beta)^{\frac{1}{4(2\lambda+1)}}\right].
\end{align*}
We can multiply the integrand by $x^q/x^q$~\cite{Capozziello_2024}, choosing $q$ such that $q+[2(2\lambda+1)]^{-1}$ is a positive integer. According to the Hadamard prescription, the resulting integral is then taken to vanish as $x\to0$.
By contrast, the term quadratic in $\tilde{\varepsilon}'$ and the term proportional to $\tilde{\varepsilon}''$ remain ill-defined and do not vanish identically in the distributional treatment near $x=0$. This implies that, differently from the nonrotating case, contributions depending on the rotation parameter $a$ do not vanish at the event horizon. The same procedure and conclusions can be extended to all components of the Riemann and Weyl tensors.

Despite the presence of jump discontinuities $[R^{\alpha}_{\beta\mu\nu}] \neq 0$ and $[C^{\alpha}_{\beta\mu\nu}] \neq 0$, the Riemann and Weyl tensors contain no distributional contributions in the exterior region $r>r_+$. All curvature computations, including the Riemann, Ricci, Weyl tensors, and associated invariants, were performed in \textsc{Mathematica} starting from the metric defined in Eq.~\eqref{eq:metrica di lqek (BL)}. The code is available at \cite{gitnotebook}. By evaluating the Kretschmann invariant \(\mathcal{K} = R_{\mu\nu\rho\sigma}R^{\mu\nu\rho\sigma}\) \cite{Ferrari2021}, one gets for $r>r_+$:
\begin{equation}
\begin{split}
    \mathcal{K}(r,\theta) =&
    \frac{48M^2(r^6-15 a^2r^4 \cos^2\theta )}{\rho^{12}} 
    \\&
    +\frac{48M^2(15 a^4 r^2 \cos^4\theta-a^6 \cos^6\theta)}{\rho^{12}},
\end{split}
\label{eq:krets}
\end{equation} 
which coincides with the standard Kerr result \cite{Chrusciel:2019xuf}, in the limit where the regularized function approaches the sign function. Similarly, the Ricci tensor vanishes for $r>r_+$ in this limit. The remaining ill-defined contributions are associated with a surface stress--energy tensor $S_{\mu\nu}$ localized at the event horizon \cite{Poisson_2004}, whose physical nature remains to be established. The difficulties associated with the regularization procedure can be further examined through the explicit expression for the Ricci scalar:
\begin{equation*}
\begin{split}
R=&\frac{4Mr^2(a^2+r^2)(-4\tilde{\varepsilon}\tilde{\varepsilon}'+M(\tilde{\varepsilon}')^2)}{8 \rho^6 \tilde{\varepsilon}^2}\\&
+\frac{4M\rho^2 (2(a^2+r^2)\tilde{\varepsilon}\tilde{\varepsilon}'-Mr^2 (\tilde{\varepsilon}')^2)}{8 \rho^6 \tilde{\varepsilon}^2}\\&
+\frac{4\rho^4 ((4(M-r)\tilde{\varepsilon}\tilde{\varepsilon}'+\Delta (\tilde{\varepsilon}')^2)-2\Delta \tilde{\varepsilon} \tilde{\varepsilon}'')}{8 \rho^6 \tilde{\varepsilon}^2}.
\end{split}
\label{eq:ricci}
\end{equation*}
We now turn our attention to the behavior of a particular class of observers approaching the LEK black hole.

\subsection{Velocity of a ZAMO observer}
\begin{figure}[ht!]
	\centering
    \includegraphics[width=.99\columnwidth]{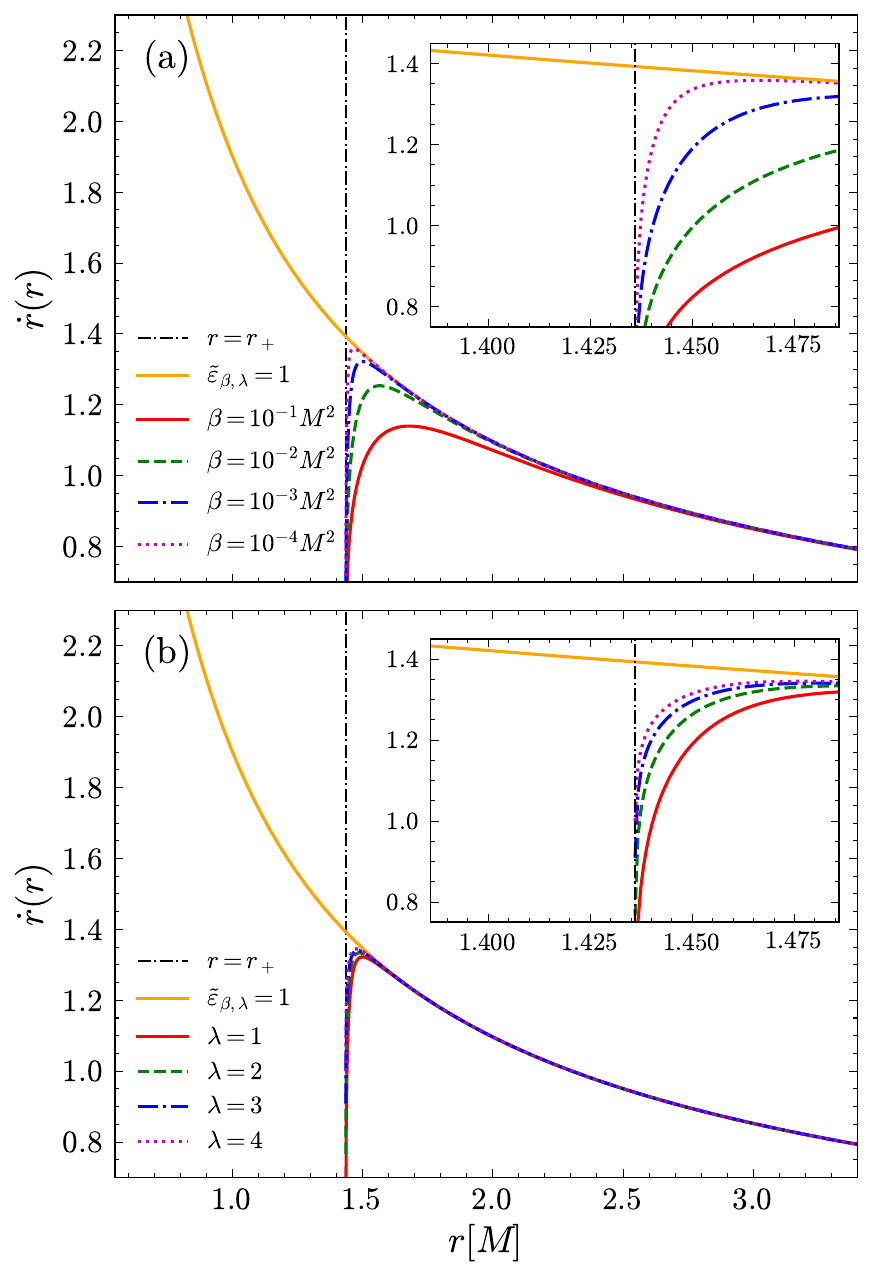}
	\caption{\textit{Top}: radial velocity in Eq.~\eqref{eq:velocità zamo regolarizzazione} as a function of $\beta$ for a black hole of mass $M = 1$, spin $a = 0.9M$ and $\lambda = 1$. The orange solid line represents the standard Kerr velocity, while the vertical line marks the location of the event horizon $r_{+}$. The inset shows the near--horizon behavior. \textit{Bottom}: same as top panel but as a function of $\lambda$ and for $\beta = 0.1M^2$.}
	\label{fig:ur lambda}
\end{figure}

Thanks to the approximating function in Eq.~\eqref{eq:epsilon_smooth}, we may analyze the behavior of the radial component of the four-velocity of a ZAMO observer. Starting from the normalization condition in Eq.~\eqref{eq:norma quadrivelocità} and employing the metric in Eq.~\eqref{eq:metrica di lqek (BL)} in Boyer–Lindquist coordinates, it is straightforward to show that, when the motion is restricted to the equatorial plane, the radial velocity of a ZAMO observer assumes the form
\begin{equation}
\begin{split}
\dot{r}^{2}
=&
\frac{\Delta}{r^{2}}
\Bigg[
-\tilde{\varepsilon}
+\tilde{\varepsilon}\left(1 - \frac{2M}{r}\right)\dot{t}^{2}\Bigg]
\\&+\frac{\Delta}{r^{2}}\Bigg(\frac{\sqrt{\tilde{\varepsilon}}\,4Ma}{r}\,\dot{t}\dot{\varphi}
-\Xi\,\dot{\varphi}^{2}
\Bigg),
\end{split}
\label{eq:ur epslicito}
\end{equation}
and 
\begin{align*}
        &E
        = \tilde{\varepsilon}^{2}\left(1 - \dfrac{2M}{r}\right)\dot{t}
        + \tilde{\varepsilon}\sqrt{\tilde{\varepsilon}}\, \dfrac{2Ma}{r}\,\dot{\varphi},\\[6pt]
        &L
        = -\sqrt{\tilde{\varepsilon}}\,\dfrac{2Ma}{r}\,\dot{t}
        + \Xi\,\dot{\varphi}
        \;\longrightarrow\; 0,
\end{align*}
are the constants of motion associated with the static $k^\mu=\delta^{\mu t}$ and rotational Killing vectors $m^\mu=-\frac{g_{t\varphi}}{g_{\varphi\varphi}}\delta^{\mu \varphi}$, and $\Xi(r)\equiv \Sigma(r,\frac{\pi}{2})$. Since we are considering a family of observers falling radially from rest at infinity, 
we define the conserved energy as
\begin{equation}
    E = -\,\tilde{\varepsilon}\,u^\mu k_\mu \,,
\label{eq:energia}
\end{equation}
which in our framework naturally reduces to $E = \tilde{\varepsilon}^{2}$.
With this choice, we obtain
\begin{equation}
    \dot{r}
    = -\sqrt{\tilde{\varepsilon}}\,
      \sqrt{\frac{2M(r^{2}+a^{2})}{r^{3}}}\,.
\label{eq:velocità zamo regolarizzazione}
\end{equation}

Using the regularized signature-changing function in Eq.~\eqref{eq:epsilon_smooth}, we examine the behavior of $\dot{r}$ near the event horizon. Panel (a) of Fig.~\ref{fig:ur lambda} illustrates the dependence on $\beta$, which determines the width of the transition layer. As $\beta$ decreases, the radial velocity increasingly mimics the classical Kerr profile for $r>r_+$, with deviations confined to a progressively thinner region around the horizon. Panel (b) shows the effect of $\lambda$, which governs how sharply the function approaches its asymptotic values; larger values of $\lambda$ result in a steeper drop of $\dot{r}$ as $r\to r_+$. In both cases, the radial velocity of a freely falling ZAMO observer vanishes at the horizon, in contrast to the standard Kerr behavior given in Eq.~\eqref{eq:metrica di kerr classica (BL)}
\begin{equation*}
    \lim_{r\rightarrow r_+}\dot{r}(r)=0\,.
\end{equation*}
As a result, freely falling observers slow down progressively and come to rest at the horizon. A comparable behavior is observed for the angular velocity of ZAMO observers
\begin{equation*}
    \Omega \equiv \frac{\dot{\varphi}}{\dot{t}} = \sqrt{\tilde{\varepsilon}}\,\frac{2 M a}{\Xi\, r}\,,
\end{equation*}
which also vanishes at the horizon. We discuss the implications of such findings in Secs.~\ref{sec:risultati} and \ref{sec:conclusione}.

\section{Geodesics analysis}
\label{sec:risultati}

In the previous sections, we introduced the LEK metric and investigated the limitations of the Hadamard regularization scheme in the rotating case. In this section, we present the main results and their physical implications, starting from the metric in Boyer–Lindquist coordinates $\{t, r, \theta, \varphi\}$ given in Eq.~\eqref{eq:metrica di lqek (BL)}.

We begin by analyzing the dynamics of an accelerated observer approaching the event horizon, though not sufficiently close to become trapped inside the black hole. The motion of the observer is governed by the geodesic equation for the four-velocity $u^\mu$
\begin{equation}
	\frac{d u^\mu}{d\sigma} + \Gamma^\mu_{\nu\gamma}\, u^\nu u^\gamma = 0\,.
	\label{eq:geodetiche}
\end{equation}
Here \(u^\mu\) denotes the four-velocity defined in Eq.~\eqref{eq:quadrivelocità}, $\sigma$ is the affine parameter introduced in Sec.~\ref{sec:metrica di lqek}, which coincides with the proper time $\tau$ in the Lorentzian region, and $\Gamma^\mu_{\nu\gamma}$ are the Christoffel symbols. Since this class of geodesics is confined to the exterior region (so that $r > r_{+}$ always holds), the normalization condition in Eq.~\eqref{eq:norma quadrivelocità} reduces to the standard form \cite{Ferrari2021}:
\begin{equation*}
	g_{\mu\nu} u^\mu u^\nu = \kappa =
	\begin{cases}
		-1 & \text{timelike},\\
		0  & \text{null},\\
		+1 & \text{spacelike}.
	\end{cases}
\end{equation*}
With the normalization conditions specified, we numerically integrated the geodesic equations in Eq.~\eqref{eq:geodetiche} using \textsc{Mathematica} and its built-in \textsc{NDSolve} function. The numerical values of the parameters and initial conditions employed in the integration are reported in Tab.~\ref{tab:1}.

\begin{table}[ht!]
	\centering
	\caption{Initial conditions used for the numerical integration. In all cases we set $a = 0.99$ and $M = 1$, and set the initial values $t(0)=0$, $\theta(0)=\pi/2$, $\varphi(0)=\pi$. In the LEK case we use the continuous signature-changing function defined in Eq.~\eqref{eq:epsilon_smooth} with $\beta = 10^{-3} M^{2}$ and $\lambda = 1$.
    }
	\begin{tabular}{c|ccccccc}
		\toprule
		Configuration & $r(0)$ & $\dot{t}(0)$ & $\dot{r}(0)$ & $\dot{\theta}(0)$ & $\dot{\varphi}(0)$ & $u^\mu u_\mu$ \\ \hline
		A & $2.200$ & $12.245$ & $-0.001$ & $2.000$ & $3.000$ & $0$ \\
		B & $3.200$ & $1.516$ & $-0.050$ & $0.300$ & $0.050$ & $0$ \\
		C & $5.000$ & $7.780$ & $-3.000$ & $0.200$ & $1.000$ & $-1$  \\
        D & $3.200$ & $2.200$ & $0.000$ & $0.300$ & $0.185$ & $-1$ \\
		\hline
	\end{tabular}
	\label{tab:1}
\end{table}

\begin{figure*}[ht!]
  \centering
  

    \includegraphics[width=0.9\textwidth]{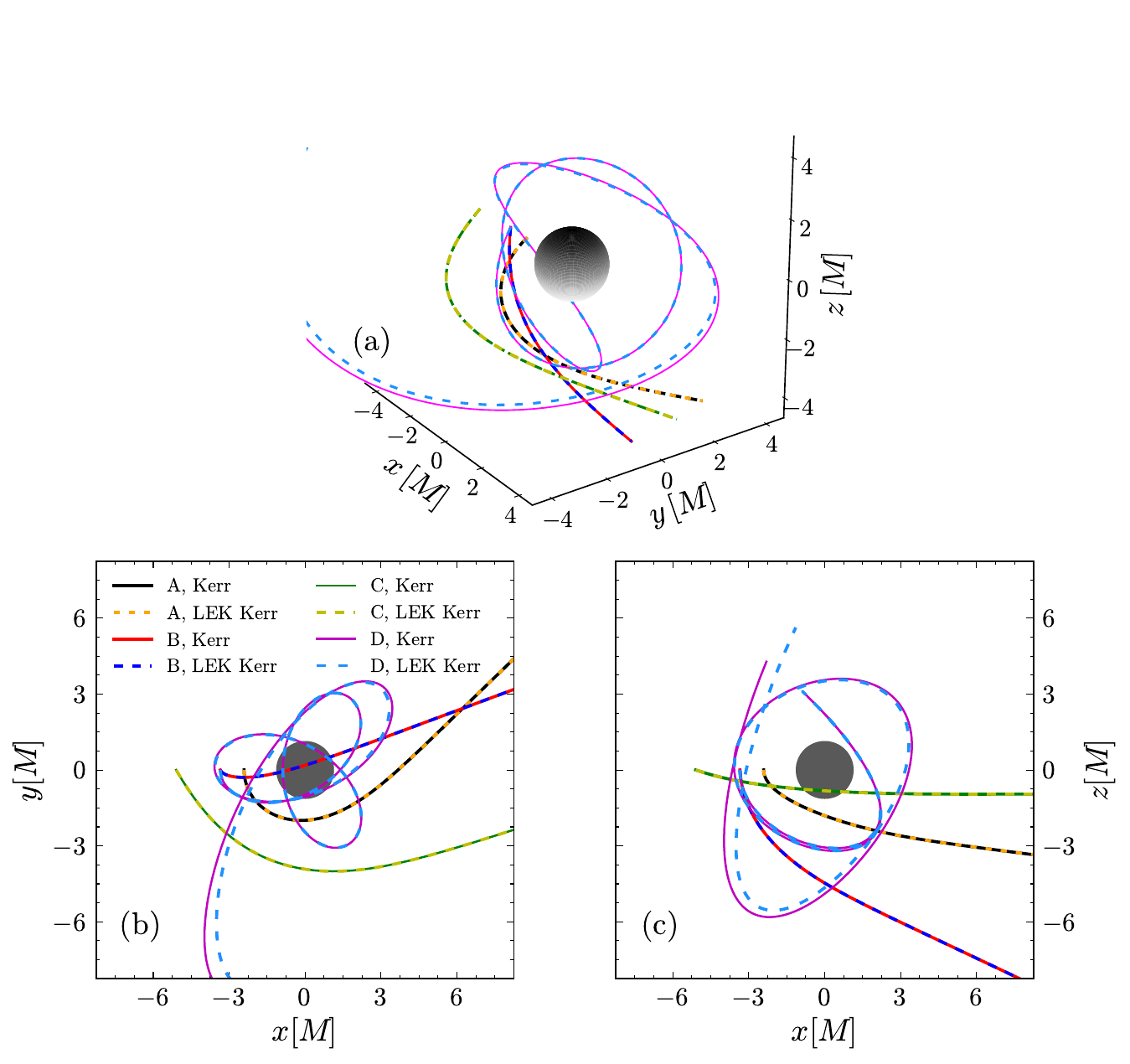}
  \caption{\textit{Top}: 3D view of timelike geodesics and null geodesics obtained in the Kerr and LEK spacetimes from the initial conditions described in Tab.\ref{tab:1}. \textit{Bottom}: projections of the top panel on the $x$-$y$ (left) and $x$-$z$ (right) planes.}
  \label{fig:scattering-normale}
\end{figure*}

In order to visualize the spatial trajectories, we employed Cartesian coordinates. 
The transformation from Boyer--Lindquist to Cartesian coordinates 
$\{x,y,z\}$ is given by (see Refs.~\cite{Ferrari2021,finch2013painlevegullstrandtypecoordinatesfivedimensionalmyersperry}):
\begin{equation*}
\begin{cases}
    x = \sqrt{r^2+a^2} \sin\theta \cos\varphi ,\\
    y = \sqrt{r^2+a^2} \sin\theta \sin \varphi,\\
    z = r \cos\theta.
\end{cases}
\label{eq:KS-BL}
\end{equation*}
From Fig.~\ref{fig:scattering-normale} we clearly observe that, for geodesics A, B and C confined to the Lorentzian region, there is no deviation from the classical Kerr spacetime. These geodesics, referred to as scattering geodesics, undergo a deflection and escape to $r\to\infty$, without significantly differing from the trajectories obtained from the Kerr metric in Eq.~\eqref{eq:metrica di kerr classica (BL)}. This occurs because the radial component of the four-position vector $r(\sigma)$, remains larger than the distance
\begin{equation}
    r_{L}\approx r_+ + 4\sqrt{\beta}\,,
\end{equation}
along the entire trajectory and because the particle moves away indefinitely. This distance defines the radial scale within which the signature change is confined in the region $\mathscr{M}_{+}$ and is directly determined by the parameters $\beta$ and $\lambda$. We can therefore conclude that, if $r(\sigma) > r_{L}, \,\forall \sigma$, then the scattering geodesic coincides with that obtained from the Kerr metric in Eq.~\eqref{eq:metrica di kerr classica (BL)}. Therefore, we can infer that the observable deviations, obtained through the numerical integration of real-valued scattering geodesics in the Lorentzian region, are confined to a region around the event horizon with thickness
\begin{equation}
    \Delta r_{\beta,\lambda}(\eta)\approx  2\sqrt{\beta}\sqrt{\frac{\eta^{4\lambda+2}}{1-\eta^{4\lambda+2}}}\approx2|r_L-r_+|\,,
\end{equation}
where $\eta$ denotes the completion fraction of the transition, which is defined as the module of \eqref{eq:epsilon_smooth}. By adopting the parameter values used in the numerical integration in Tab.~\ref{tab:1} and setting $\eta=0.99$, we find that, in our case, $r_{L}\approx 1.268\,M$.
For the chaotic geodesic D, the same considerations do not apply. In this case, the particle spends an indefinitely large proper time in the vicinity of the event horizon. As a result, the deviation from the geodesic in the Kerr spacetime increases with growing $\sigma$, leading to a different trajectory. All these considerations suggest that novel physical effects may arise from tiny modifications at the horizon scale.

On the other hand, if we focus on the specific class of observers falling into the black hole, substantial differences emerge relative to the classical case. Let us therefore consider observers approaching the event horizon radially, with vanishing angular momentum and constrained to the equatorial plane. Starting from Eq.~\eqref{eq:ur epslicito}, it is straightforward to derive the following expressions by imposing $L = 0$ and $\theta = \pi/2$:
\begin{equation}
\begin{split}
\dot{r}^{2}
=&\;
\frac{\Delta}{r^{2}}
\Bigg[
-\tilde{\varepsilon}
+ \tilde{\varepsilon}\left(1 - \frac{2M}{r}\right)
\left(\frac{\Xi E}{\Delta \tilde{\varepsilon}^{2}}\right)^{2}
\\[4pt]
&\quad
+ \frac{\sqrt{\tilde{\varepsilon}}\, 4Ma}{r}
\left(\frac{\Xi E}{\Delta \tilde{\varepsilon}^{2}}\right)
\left(\frac{\sqrt{\tilde{\varepsilon}}\, 2MaE}{\tilde{\varepsilon}^{2} r\, \Delta}\right)
\\[4pt]
&\quad
- \Xi 
\left(\frac{\sqrt{\tilde{\varepsilon}}\, 2MaE}{\tilde{\varepsilon}^{2} r\, \Delta}\right)^{2}
\Bigg] \,,
\end{split}
\label{eq:ur geodetiche}
\end{equation}
\begin{equation}
    \dot{t}
    = \frac{\Xi E}{\Delta\, \tilde{\varepsilon}^{2}}\,,
    \label{eq:ut geodetiche}
\end{equation}
\begin{equation}
    \dot{\varphi}
    = \frac{\sqrt{\tilde{\varepsilon}}\, 2MaE}{\tilde{\varepsilon}^{2}\, r\, \Delta}\,.
    \label{eq:uphi geodetiche}
\end{equation}

An important aspect concerns the behavior of these components near the horizon. Substituting $\tilde{\varepsilon}=0$ directly into Eqs.~\eqref{eq:ur geodetiche},~\eqref{eq:ut geodetiche} and \eqref{eq:uphi geodetiche} leads to divergences in all quantities. Although the divergence of $\dot{t}$ and $\dot{\varphi}$ is consistent with the usual Lorentzian Kerr description, the radial velocity $\dot{r}$ behaves differently from the case of an observer falling freely from rest at infinity and takes the form given in Eq.~\eqref{eq:velocità zamo regolarizzazione}. The divergence in Eqs.~\eqref{eq:ur geodetiche} can be regularized with a suitable redefinition of the constant $E$ compatible with Eq.~\eqref{eq:energia}. Specifically, we set $E^2=\tilde{\alpha}^{2}\tilde{\varepsilon}^{4}$, where $\tilde{\alpha}^2$ is a positive and bounded function. This choice is motivated by the behavior of an observer starting at rest from a finite distance $r_i > r_{+}$, for which Eq.~\eqref{eq:ur geodetiche} yields
\begin{equation*}
E^{2} = \frac{r_i \big(r_i^{2} - 2 M r_i + a^{2}\big)}{r_i^{3} + a^{2}(2M + r_i)}.
\end{equation*}
This expression satisfies $0 < E^{2} < 1$ in the Lorentzian region $r>r_+$, and ensures that $\tilde{\alpha}^{2}$ is indeed a positive and bounded function. After this step, the radial component recovers the same qualitative features as Eq.~\eqref{eq:velocità zamo regolarizzazione}: it vanishes on the signature-change surface and becomes imaginary for $r<r_+$. A similar discussion can be made for the angular velocity $\Omega$, an indication that beyond the event horizon the metric acquires a quasi-Euclidean structure and an imaginary time coordinate emerges.

To determine whether these observers actually reach the horizon, we follow the procedure presented in \cite{Bartolo_2025}, which consists in computing the proper time required to arrive at $r = r_{+}$. Since
\begin{equation}
\sigma(r) = \int_{r_+}^{r_0} \frac{1}{\dot{r}(r)}\, dr \qquad (r_0 > r_+)
\label{eq:tempo proprio finito}
\end{equation}
is clearly convergent (with $E \neq 0$ in the Lorentzian region), any ZAMO observer\footnote{Here, we consider freely infalling ZAMO observers (e.g., as defined in Doran coordinates) rather than stationary ZAMOs at fixed radius.} whose motion is confined to the equatorial plane reaches the event horizon in a finite proper time. While this conclusion departs from that of~\cite{Capozziello_2024}, we can nevertheless establish that all radial geodesics remain confined to the exterior LEK region $r_+ \leq r(\sigma) < \infty$, as the quasi-Euclidean interior is physically inaccessible. This occurs because, within such domain, the metric and velocities become imaginary. Therefore, we can conclude that, although ZAMO observers reach the event horizon, none of them can proceed further, as real-valued geodesics cannot be extended into the region $\mathscr{M}_-$.

\begin{figure}[ht!]
	\centering
	\includegraphics[width=.99\columnwidth]{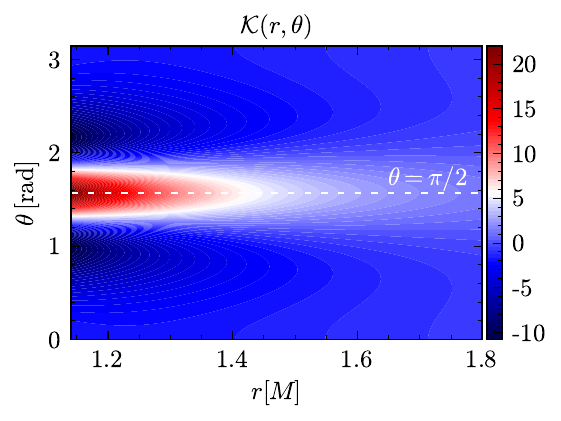}
	\caption{Kretschmann invariant $\mathcal{K}(r,\theta)$ defined in Eq.~\eqref{eq:krets} in the region $r > r_+$. In constructing this plot, we set $\tilde{\varepsilon}=1$, since the analysis is restricted to the exterior region $\mathscr{M}_+$.}
	\label{fig:kretschmann}
\end{figure}

A key implication of our analysis concerns the causal structure of the spacetime: since no geodesic can be extended past the event horizon, the motion of ZAMO observers ceases exactly at the event horizon and the Kerr singularity $r=0$ and $\theta=\pi/2$ remains dynamically inaccessible. It is worth noting that, in the limit where $\tilde{\varepsilon}$ approaches the sign function, as shown in Fig.~\ref{fig:kretschmann}, the Kretschmann scalar remains finite along all trajectories confined to the Lorentzian region $\mathscr{M}_+$.

\section{Discussion} 
\label{sec:conclusione}
We have proposed a new solution of the Einstein equations describing a rotating black hole, obtained by introducing a signature change across the outer horizon of a Kerr black hole. The resulting LEK metric represents a natural extension of the non-rotating case.

The most significant feature emerging from our analysis is that, unlike the LES case, the interior region $\mathscr{M}_-$ does not become purely Euclidean. Since only the time coordinate undergoes an imaginary continuation, the metric tensor becomes complex and acquires a genuinely quasi-Euclidean structure. On the other hand, in the exterior region $\mathscr{M}_+$ the geometry reproduces the standard Kerr spacetime and becomes degenerate at $r = r_+$.

We have shown that introducing the function $\tilde{\varepsilon}(r)$ in Eq.~\eqref{eq:epsilon discontinua} leads to discontinuities in the metric components and their first derivatives across the signature-change hypersurface $\mathcal{S}$. However, the application of Hadamard regularization eliminates only a part of the ill-defined distributional contributions to the Riemann and Weyl tensors. Consequently, the possible presence of matter shells or impulsive gravitational waves localized at the event horizon cannot be excluded. Such contributions may require a description of the LEK geometry in terms of the Einstein field equations with distributional sources, within extensions of general relativity that admit degenerate metrics. Nevertheless, it is worth emphasizing that, for $r>r_+$, the standard Kerr geometry is exactly recovered, with $R_{\mu\nu}=0$.

From a dynamical perspective, the geodesic analysis presented in Sec.~\ref{sec:risultati} reveals a significant departure from the classical Kerr scenario. Scattering geodesics that do not approach closely the horizon behave identically to those of the standard solution, in contrast to chaotic geodesics, as shown by the numerical trajectories in Fig.~\ref{fig:scattering-normale}. Moreover, for ZAMO observers in radial free fall on the equatorial plane, both the radial and angular velocities vanish exactly at the horizon and become imaginary for $r < r_+$. The explicit calculation of the proper time $\sigma(r)$ in Eq.~\eqref{eq:tempo proprio finito} demonstrates that these observers reach the event horizon in a finite proper time, in agreement with \cite{Bartolo_2025}. However, their real-valued geodesics cannot be extended into the interior region, as they terminate at the signature-change hypersurface. This indicates that the Lorentzian region $\mathscr{M}_+$ of the spacetime is geodesically incomplete \cite{Samuel:2015oea}. As a result, the ring singularity remains dynamically inaccessible, thereby avoiding its physical manifestation \cite{Capozziello:2025wwl}—in contrast to the standard Lorentzian picture, where the singularity is reached in a finite proper time. 

We interpret the termination of radial geodesics at the horizon as a manifestation of atemporality—a dynamical mechanism encoded in the Kretschmann scalar $\mathcal{K}$ \cite{Capozziello_2024}. In the rotating case, this prevents any observer from reaching the ring singularity of the Kerr metric, as real-valued geodesics cannot be extended into the region where the metric becomes complex. Inside the horizon, the time coordinate and velocities become imaginary, signaling the breakdown of Lorentzian dynamics. The degree of atemporality depends on both the black hole mass $M$ and spin $a$, reflecting a fundamental transition in the spacetime structure. This mechanism may yield observable consequences: the vanishing of radial and angular velocities near the horizon suggests a possible accumulation of matter, potentially enhancing the brightness profile or luminosity at the shadow's edge or an increased degree of symmetry, as a direct consequence of frame dragging in the innermost regions \cite{Battista:2026nsx}. Future observational campaigns by the Event Horizon Telescope collaboration (see Ref. \cite{EventHorizonTelescope:2025dua} and the new approach in Ref. \cite{Janssen:2025vpr}), aimed at resolving the fine structure of photon rings, may provide hints in this direction.

This framework provides a physical interpretation of the Wick rotation—commonly used in quantum gravity and cosmology \cite{Esposito:1992xz,2005APS..TSS.AB001A}—by linking the emergence of imaginary time to a transition from Lorentzian to complex geometry. The LEK framework thus provides an alternative geometric approach to signature transitions in rotating black holes, based on a formal regularization prescription without modifying the gravitational action. Its consistency with the Einstein field equations across the transition hypersurface, however, remains to be demonstrated (see, e.g., \cite{Dymnikova:1992ux, Hayward:2005gi, Bambi2013, Platania:2019kyx, Eichhorn:2021etc, Ghosh:2022gka, Delaporte:2022acp}).

This scenario opens several avenues for future developments. A natural extension would be to apply this approach to charged black holes, in order to assess the robustness of the signature-change regularization. Another equally important direction concerns the quantum treatment of particles within the Lorentzian–quasi-Euclidean framework: one should understand how the wavefunction of a particle evolves as it approaches the signature-change surface, and whether quantum tunneling phenomena into the interior complex region may arise \cite{Sakurai:2011zz, Majhi:2010onr}.
Furthermore, it is essential to investigate the behavior of the Kretschmann scalar at the event horizon in order to determine whether any additional curvature singularities arise at the transition hypersurface~\cite{Hawking:1970zqf,Magalhaes:2024smm}.

Finally, a complete characterization of the geometric structure of the quasi-Euclidean region is still needed, both to construct a globally consistent extension of the spacetime and to clarify the role of atemporality in the rotating case. These aspects represent the next step toward assessing the effectiveness of the Lorentzian–quasi-Euclidean paradigm and its potential relevance for the actual observability of rotating black holes. We also plan to implement a transition directly into a fully Euclidean region, focusing in particular on extremal rotating black holes ($a = M$).

\begin{acknowledgments}
G. F. gratefully acknowledges the support of University of Calabria through a research fellowship funded by DR 1688/2023. S. S. acknowledges the support provided by ``ICSC - Centro Nazionale di Ricerca in High Performance Computing, Big Data and Quantum Computing - and hosting entity, funded by European Union-NextGenerationEU''. Authors acknowledge computational resources for simulations and analysis from the Alarico HPPC Computing Facility at the University of Calabria.
\end{acknowledgments}

\appendix
\section{Natário Coordinates}\label{sec:appendice}
In Sec.~\ref{sec:metrica di lqek}, we adopt the Doran coordinate system \cite{Doran_2000} to express the metric in Eq.~\eqref{eq:metrica di lqek (BL)} in a horizon-penetrating form. This choice is not unique: one may instead consider the Natário coordinates $\{t', r, \theta, \varphi'\}$, which also belong to the Gullstrand–Painlevé class. Here, we derive the Natário coordinates for the Lorentzian–quasi-Euclidean Kerr metric by seeking a transformation of the form \cite{Nat_rio_2009}
\begin{equation}
\begin{cases}
dt = dt' + \alpha(r,\theta)\, dr + \gamma(r,\theta)\, d\theta, \\[4pt]
d\varphi = d\varphi' + \beta(r,\theta)\, dr + \delta(r,\theta)\, d\theta,
\end{cases}
\label{eq:natario}
\end{equation}
where $\alpha$, $\beta$, $\gamma$, and $\delta$ are functions to be determined.
Substituting this transformation into Eq.~\eqref{eq:metrica di lqek (BL)} yields
\begin{equation*}
\begin{split}
ds^{2} &= 
-\tilde{\varepsilon}\left(1 - \frac{2Mr}{\rho^{2}}\right)
(dt' + \alpha\,dr + \gamma\,d\theta)^{2}
+ \frac{\rho^{2}}{\Delta}\, dr^{2}
\\[3pt]
&\quad + \rho^{2}\, d\theta^{2}
+ \Sigma \sin^{2}\theta\,(d\varphi' + \beta\,dr + \delta\,d\theta)^{2}
\\[3pt]
&\quad - \sqrt{\tilde{\varepsilon}}\,\frac{4 M r a \sin^{2}\theta}{\rho^{2}}
(dt' + \alpha\,dr + \gamma\,d\theta)\,
d\varphi'
\\[3pt]
&\quad - \sqrt{\tilde{\varepsilon}}\,\frac{4 M r a \sin^{2}\theta}{\rho^{2}}
(dt' + \alpha\,dr + \gamma\,d\theta)\,
 \beta\,dr
\\[3pt]
&\quad - \sqrt{\tilde{\varepsilon}}\,\frac{4 M r a \sin^{2}\theta}{\rho^{2}}
(dt' + \alpha\,dr + \gamma\,d\theta)\,
 \delta\,d\theta.
\end{split}
\end{equation*}
Requiring that the coefficient of the mixed term $dr\, d\varphi'$ vanish yields
\begin{equation*}
    \beta = \sqrt{\tilde{\varepsilon}}\frac{2 M r a}{\rho^{2}\Sigma}\,\alpha 
    \;=\; \Omega\,\alpha\,.
\end{equation*}
This implies that the angular velocity of a zero–angular–momentum observer,
dropped from infinity in the new coordinates, is still given by
\begin{equation*}
    \Omega(r,\theta)
    \equiv 
    -\frac{g_{t\varphi}}{g_{\varphi\varphi}}
    =
    \sqrt{\tilde{\varepsilon}}
    \frac{2 M r a}{\rho^{2}\Sigma}\,.
\end{equation*}
Assuming that the proper radial velocity in the new coordinates is still
\begin{equation*}
    v(r,\theta)
    \equiv
    -\sqrt{\tilde{\varepsilon}}\,
    \frac{\sqrt{2 M r (r^{2}+a^{2})}}{\rho^{2}}\,,
\end{equation*}
the metric in the new coordinate system must take the form
\begin{equation*}
\begin{split}
ds^{2} =\;&
-\tilde{\varepsilon}\,(dt')^{2}
+ \gamma_{rr}\,(dr - v\,dt')^{2}
+ 2\,\gamma_{r\theta}\,(dr - v\,dt')\, d\theta
\\&
+ \gamma_{\theta\theta}\, d\theta^{2} 
+ \Sigma \sin^{2}\theta\,(d\varphi' - \Omega\,dt')^{2}
\\&
+ 2\,\gamma_{\theta\varphi}\, d\theta\,(d\varphi' - \Omega\,dt')\,.
\end{split}
\end{equation*}
By matching the coefficients of $(dt')^{2}$ and the mixed term $dt'\,dr$ in the transformed metric, one obtains
\begin{equation*}
    \gamma_{rr}
    = \frac{\rho^{2}}{\Sigma}\,, \quad
    \alpha
    = -\frac{\sqrt{2 M r (r^{2}+a^{2})}}{\sqrt{\tilde{\varepsilon}}\;\Delta}\,.
\end{equation*}
In particular, $\alpha$ depends only on $r$. Since the combination  
$\alpha\,dr + \gamma\,d\theta$ must be an exact differential, $\gamma$ can only depend on $\theta$; imposing that $\gamma$ vanish at $r = +\infty$ yields $\gamma = 0$.
This equation also determines $\beta$ through the relation  
\[
\beta = \Omega\,\alpha\,.
\]
Because the 1–form $\beta\,dr + \delta\,d\theta$ must also be exact, we obtain
\begin{equation*}
    \delta
    = -\int_{r}^{+\infty} \frac{\partial \beta}{\partial \theta}\, dr
    = -a^{2}\sin(2\theta)\int_{r}^{+\infty}\frac{v\,\Omega}{\tilde{\varepsilon}\Sigma}\, dr\,.
\end{equation*}
Matching the coefficients of $dr^{2}$ and $dr\, d\theta$ yields
\begin{equation*}
    \alpha^{2}
    = \frac{2 M r (r^{2}+a^{2})}{\tilde{\varepsilon}\,\Delta^{2}}\,, \quad
    \gamma_{r\theta} = 0\,.
\end{equation*}
The coefficients of $dt'\, d\varphi'$ automatically agree, and to match the coefficients of $dt'\, d\theta$ we must impose
\begin{equation*}
    \gamma_{\theta\varphi}
    = \Sigma \sin^{2}\theta \,\delta\,,
\end{equation*}
which is precisely the necessary condition for the coefficients of $d\theta\, d\varphi'$ to coincide. Finally, considering the coefficients of $d\theta^{2}$ gives
\begin{equation*}
    \gamma_{\theta\theta}
    = \rho^{2}
    + \Sigma \sin^{2}\theta\;\delta^2\,.
\end{equation*}
From the results obtained, we can state that the coordinate transformation in Eq.~\eqref{eq:natario} indeed leads to a Painlevé–Gullstrand form of the LEK metric:
\begin{equation}
\begin{split}
(ds^{2})_{\text{Nat\'ario}} =\;&
-\tilde{\varepsilon}\,(dt')^{2}
+ \frac{\rho^{2}}{\Sigma}\,(dr - v\,dt')^{2}
+ \rho^{2}\, d\theta^{2}
\\
&+ \Sigma \sin^{2}\theta\,
\big(d\varphi' + \delta\, d\theta - \Omega\, dt'\big)^{2}\,.
\end{split}
\end{equation}
The corresponding coordinate transformation can be summarized as
\begin{equation}
    \begin{cases}
    dt' = dt - \alpha\, dr, \\[4pt]
    d\varphi' = d\varphi - \alpha\,\Omega\, dr - \delta\, d\theta,
    \end{cases}
\label{eq:natario2}
\end{equation}
which confirms that the Natário transformation is valid and that its coordinates (like Doran’s) penetrate the horizon $\mathcal{S}$ (even though $\alpha$ and $\beta$ diverge, the resulting metric remains regular).
Despite the removal of the pathology at $r = r_+$, we ultimately chose not to work in this coordinate system because of the function $\delta$ in Eq.~\eqref{eq:natario2}. In fact, $\delta$ is given by a nontrivial integral, with no known closed form, and it introduces additional couplings among the coordinates. For these reasons, in Sec.~\ref{sec:metrica di lqek} we adopted the Doran coordinate system instead.

\bibliography{biblio}

@article{Boyer:1966qh,
    author = "Boyer, Robert H. and Lindquist, Richard W.",
    title = "{Maximal analytic extension of the Kerr metric}",
    doi = "10.1063/1.1705193",
    journal = "J. Math. Phys.",
    volume = "8",
    pages = "265",
    year = "1967"
}

@article{Capozziello:2025wwl,
    author = "Capozziello, Salvatore and Battista, Emmanuele and De Bianchi, Silvia",
    title = "{Null geodesics, causal structure, and matter accretion in Lorentzian-Euclidean black holes}",
    eprint = "2507.08431",
    archivePrefix = "arXiv",
    primaryClass = "gr-qc",
    doi = "10.1103/ybjp-8w2w",
    journal = "Phys. Rev. D",
    volume = "112",
    number = "4",
    pages = "044009",
    year = "2025"
}

@article{Samuel:2015oea,
    author = "Samuel, Joseph",
    title = "{Wick Rotation in the Tangent Space}",
    eprint = "1510.07365",
    archivePrefix = "arXiv",
    primaryClass = "gr-qc",
    doi = "10.1088/0264-9381/33/1/015006",
    journal = "Class. Quant. Grav.",
    volume = "33",
    number = "1",
    pages = "015006",
    year = "2016"
}

@article{LIGOScientific:2025hdt,
    author = "Abac, A. G. and others",
    collaboration = "LIGO Scientific, VIRGO, KAGRA",
    title = "{GWTC-4.0: An Introduction to Version 4.0 of the Gravitational-Wave Transient Catalog}",
    eprint = "2508.18080",
    archivePrefix = "arXiv",
    primaryClass = "gr-qc",
    reportNumber = "LIGO-P2400293",
    month = "8",
    year = "2025",
    journal = {arXiv preprint}
}

@article{LIGOScientific:2025yae,
    author = "Abac, A. G. and others",
    collaboration = "LIGO Scientific, VIRGO, KAGRA",
    title = "{GWTC-4.0: Methods for Identifying and Characterizing Gravitational-wave Transients}",
    eprint = "2508.18081",
    archivePrefix = "arXiv",
    primaryClass = "gr-qc",
    reportNumber = "LIGO-P2400300",
    month = "8",
    year = "2025",
    journal = {arXiv preprint}
}

@article{KAGRA:2021vkt,
    author = "Abbott, R. and others",
    collaboration = "KAGRA, VIRGO, LIGO Scientific",
    title = "{GWTC-3: Compact Binary Coalescences Observed by LIGO and Virgo during the Second Part of the Third Observing Run}",
    eprint = "2111.03606",
    archivePrefix = "arXiv",
    primaryClass = "gr-qc",
    reportNumber = "LIGO-P2000318",
    doi = "10.1103/PhysRevX.13.041039",
    journal = "Phys. Rev. X",
    volume = "13",
    number = "4",
    pages = "041039",
    year = "2023"
}

@article{LIGOScientific:2021usb,
    author = "Abbott, R. and others",
    collaboration = "LIGO Scientific, VIRGO",
    title = "{GWTC-2.1: Deep extended catalog of compact binary coalescences observed by LIGO and Virgo during the first half of the third observing run}",
    eprint = "2108.01045",
    archivePrefix = "arXiv",
    primaryClass = "gr-qc",
    reportNumber = "LIGO-P2100063",
    doi = "10.1103/PhysRevD.109.022001",
    journal = "Phys. Rev. D",
    volume = "109",
    number = "2",
    pages = "022001",
    year = "2024"
}

@article{LIGOScientific:2020ibl,
    author = "Abbott, R. and others",
    collaboration = "LIGO Scientific, Virgo",
    title = "{GWTC-2: Compact Binary Coalescences Observed by LIGO and Virgo During the First Half of the Third Observing Run}",
    eprint = "2010.14527",
    archivePrefix = "arXiv",
    primaryClass = "gr-qc",
    reportNumber = "P2000061",
    doi = "10.1103/PhysRevX.11.021053",
    journal = "Phys. Rev. X",
    volume = "11",
    pages = "021053",
    year = "2021"
}

@article{LIGOScientific:2018mvr,
    author = "Abbott, B. P. and others",
    collaboration = "LIGO Scientific, Virgo",
    title = "{GWTC-1: A Gravitational-Wave Transient Catalog of Compact Binary Mergers Observed by LIGO and Virgo during the First and Second Observing Runs}",
    eprint = "1811.12907",
    archivePrefix = "arXiv",
    primaryClass = "astro-ph.HE",
    reportNumber = "LIGO-P1800307",
    doi = "10.1103/PhysRevX.9.031040",
    journal = "Phys. Rev. X",
    volume = "9",
    number = "3",
    pages = "031040",
    year = "2019"
}

@phdthesis{Majhi:2010onr,
    author = "Majhi, Bibhas Ranjan",
    title = "{Quantum Tunneling in Black Holes}",
    eprint = "1110.6008",
    archivePrefix = "arXiv",
    primaryClass = "gr-qc",
    school = "Calcutta U.",
    year = "2010"
}

@article{Capozziello_2024,
    author = "Capozziello, Salvatore and De Bianchi, Silvia and Battista, Emmanuele",
    title = "{Avoiding singularities in Lorentzian-Euclidean black holes: The role of~atemporality}",
    eprint = "2404.17267",
    archivePrefix = "arXiv",
    primaryClass = "gr-qc",
    doi = "10.1103/PhysRevD.109.104060",
    journal = "Phys. Rev. D",
    volume = "109",
    number = "10",
    pages = "104060",
    year = "2024"
}

@book{Ferrari2021,
    author = "Ferrari, Valeria and Gualtieri, Leonardo and Pani, Paolo",
    title = "{General Relativity and its Applications}",
    doi = "10.1201/9780429491405",
    isbn = "978-0-429-49140-5, 978-0-367-62532-0",
    publisher = "CRC Press",
    month = "12",
    year = "2020"
}

@article{Hawking:1970zqf,
    author = "Hawking, S. W. and Penrose, R.",
    title = "{The Singularities of gravitational collapse and cosmology}",
    doi = "10.1098/rspa.1970.0021",
    journal = "Proc. Roy. Soc. Lond. A",
    volume = "314",
    pages = "529--548",
    year = "1970"
}

@article{Penrose:1969pc,
    author = "Penrose, R.",
    title = "{Gravitational collapse: The role of general relativity}",
    doi = "10.1023/A:1016578408204",
    journal = "Riv. Nuovo Cim.",
    volume = "1",
    pages = "252--276",
    year = "1969"
}

@article{bueno2025regularblackholesoppenheimersnyder,
    author = "Bueno, Pablo and Cano, Pablo A. and Hennigar, Robie A. and Murcia, {\'A}ngel J. and Vicente-Cano, Aitor",
    title = "{Regular black holes from Oppenheimer-Snyder collapse}",
    eprint = "2505.09680",
    archivePrefix = "arXiv",
    primaryClass = "gr-qc",
    doi = "10.1103/qrbb-mdvm",
    journal = "Phys. Rev. D",
    volume = "112",
    number = "6",
    pages = "064039",
    year = "2025"
}

@article{KLINKHAMER_2013,
    author = "Klinkhamer, F. R.",
    title = "{Black-hole solution without curvature singularity}",
    eprint = "1304.2305",
    archivePrefix = "arXiv",
    primaryClass = "gr-qc",
    reportNumber = "KA-TP-08-2013",
    doi = "10.1142/S0217732313501368",
    journal = "Mod. Phys. Lett. A",
    volume = "28",
    pages = "1350136",
    year = "2013"
}

@article{3,
    author = "Hartle, J. B. and Hawking, S. W.",
    editor = "Fang, Li-Zhi and Ruffini, R.",
    title = "{Wave Function of the Universe}",
    reportNumber = "PRINT-83-0937 (CAMBRIDGE)",
    doi = "10.1103/PhysRevD.28.2960",
    journal = "Phys. Rev. D",
    volume = "28",
    pages = "2960--2975",
    year = "1983"
}

@article{4,
    author = "Hawking, S. W. and Laflamme, R. and Lyons, G. W.",
    title = "{The Origin of time asymmetry}",
    eprint = "gr-qc/9301017",
    archivePrefix = "arXiv",
    reportNumber = "PRINT-93-0178 (DAMTP,CAMBRIDGE)",
    doi = "10.1103/PhysRevD.47.5342",
    journal = "Phys. Rev. D",
    volume = "47",
    pages = "5342--5356",
    year = "1993"
}

@article{5,
    author = "Linde, Andrei D.",
    title = "{Quantum Creation of the Inflationary Universe}",
    reportNumber = "LEBEDEV-84-8",
    doi = "10.1007/BF02790571",
    journal = "Lett. Nuovo Cim.",
    volume = "39",
    pages = "401--405",
    year = "1984"
}

@article{7,
    author = "Vilenkin, Alexander",
    title = "{The Wave function discord}",
    eprint = "gr-qc/9804051",
    archivePrefix = "arXiv",
    doi = "10.1103/PhysRevD.58.067301",
    journal = "Phys. Rev. D",
    volume = "58",
    pages = "067301",
    year = "1998"
}

@article{8,
    author = "Alexandre, Bruno and Isichei, Raymond and Magueijo, Jo{\~a}o",
    title = "{Unitary and Vilenkin{\textquoteright}s wave functions}",
    eprint = "2304.00666",
    archivePrefix = "arXiv",
    primaryClass = "hep-th",
    doi = "10.1103/PhysRevD.108.023526",
    journal = "Phys. Rev. D",
    volume = "108",
    number = "2",
    pages = "023526",
    year = "2023"
}

@article{20,
    author = "Dray, Tevian",
    title = "{Einstein's equations in the presence of signature change}",
    eprint = "gr-qc/9610064",
    archivePrefix = "arXiv",
    doi = "10.1063/1.531730",
    journal = "J. Math. Phys.",
    volume = "37",
    pages = "5627--5636",
    year = "1996"
}

@article{PhysRevD.15.2752,
    author = "Gibbons, G. W. and Hawking, S. W.",
    title = "{Action Integrals and Partition Functions in Quantum Gravity}",
    reportNumber = "PRINT-76-0995 (CAMBRIDGE)",
    doi = "10.1103/PhysRevD.15.2752",
    journal = "Phys. Rev. D",
    volume = "15",
    pages = "2752--2756",
    year = "1977"
}

@article{Baines:2020dqm,
    author = "Baines, Joshua and Berry, Thomas and Simpson, Alex and Visser, Matt",
    title = "{Darboux diagonalization of the spatial 3-metric in Kerr spacetime}",
    eprint = "2009.01397",
    archivePrefix = "arXiv",
    primaryClass = "gr-qc",
    doi = "10.1007/s10714-020-02765-0",
    journal = "Gen. Rel. Grav.",
    volume = "53",
    number = "1",
    pages = "3",
    year = "2021"
}

@misc{baines2021unitlapseformsvariousspacetimes,
      title={Unit-Lapse Forms of Various Spacetimes}, 
      author={Joshua Baines},
      year={2021},
      eprint={2104.10332},
      archivePrefix={arXiv},
      primaryClass={gr-qc},
      url={https://arxiv.org/abs/2104.10332}, 
}

@article{Corichi:1991qqo,
    author = "Corichi, Alejandro and N{\'u}{\~n}ez, Dario",
    title = "{Introduction to the ADM formalism}",
    eprint = "2210.10103",
    archivePrefix = "arXiv",
    primaryClass = "gr-qc",
    journal = "Rev. Mex. Fis.",
    volume = "37",
    pages = "720--747",
    year = "1991"
}

@article{21,
    author = "Dray, Tevian and Ellis, George and Hellaby, Charles and Manogue, Corinne A.",
    title = "{Gravity and signature change}",
    eprint = "gr-qc/9610063",
    archivePrefix = "arXiv",
    doi = "10.1023/A:1018895302693",
    journal = "Gen. Rel. Grav.",
    volume = "29",
    pages = "591--597",
    year = "1997"
}

@article{Israel1966,
    author = "Israel, W.",
    title = "{Singular hypersurfaces and thin shells in general relativity}",
    doi = "10.1007/BF02710419",
    journal = "Nuovo Cim. B",
    volume = "44S10",
    pages = "1",
    year = "1966",
    note = "[Erratum: Nuovo Cim.B 48, 463 (1967)]"
}

@book{doi:10.1142/5454,
author = {Barrabès, C and Hogan, P A},
title = {Singular Null Hypersurfaces in General Relativity},
publisher = {WORLD SCIENTIFIC},
year = {2004},
doi = {10.1142/5454},
address = {},
edition   = {},
URL = {https://www.worldscientific.com/doi/abs/10.1142/5454},
eprint = {https://www.worldscientific.com/doi/pdf/10.1142/5454}
}

@article{23,
    author = "Ellis, G. and Sumeruk, A. and Coule, D. and Hellaby, Charles",
    title = "{Change of signature in classical relativity}",
    reportNumber = "SISSA-170-91-A",
    doi = "10.1088/0264-9381/9/6/011",
    journal = "Class. Quant. Grav.",
    volume = "9",
    pages = "1535--1554",
    year = "1992"
}

@article{Barrab_s_1998,
    author = "Barrabes, C. and Hogan, P. A.",
    title = "{Lightlike signals in general relativity and cosmology}",
    eprint = "gr-qc/9806025",
    archivePrefix = "arXiv",
    doi = "10.1103/PhysRevD.58.044013",
    journal = "Phys. Rev. D",
    volume = "58",
    pages = "044013",
    year = "1998"
}

@inbook{Penrose:1972xrn,
    author = "Penrose, Roger",
    editor = "O'Raifeartaigh, L.",
    title = "{The geometry of impulsive gravitational waves}",
    booktitle = "{General relativity}: {Papers in honour of J.L. Synge}",
    pages = "101--115",
    year = "1972",  
    publisher = "Clarendon Press",
    address = "Oxford"
}

@misc{Poisson2002,
      title={A reformulation of the Barrabes-Israel null-shell formalism}, 
      author={Eric Poisson},
      year={2002},
      eprint={gr-qc/0207101},
      archivePrefix={arXiv},
      primaryClass={gr-qc},
      url={https://arxiv.org/abs/gr-qc/0207101}, 
}

@book{Poisson_2004,
    author = "Poisson, Eric",
    title = "{A Relativist's Toolkit: The Mathematics of Black-Hole Mechanics}",
    doi = "10.1017/CBO9780511606601",
    publisher = "Cambridge University Press",
    month = "12",
    year = "2009"
}

@article{Barrabes_1989,
doi = {10.1088/0264-9381/6/5/003},
url = {https://doi.org/10.1088/0264-9381/6/5/003},
year = {1989},
month = {may},
publisher = {},
volume = {6},
number = {5},
pages = {581},
author = {C Barrabes},
title = {Singular hypersurfaces in general relativity: a unified description},
journal = {Classical and Quantum Gravity}
}

@article{PhysRevD.43.1129,
    author = "Barrabes, C. and Israel, W.",
    title = "{Thin shells in general relativity and cosmology: The Lightlike limit}",
    doi = "10.1103/PhysRevD.43.1129",
    journal = "Phys. Rev. D",
    volume = "43",
    pages = "1129--1142",
    year = "1991"
}

@article{6,
    author = "Vilenkin, Alexander",
    title = "{Creation of Universes from Nothing}",
    reportNumber = "TUTP-82-8",
    doi = "10.1016/0370-2693(82)90866-8",
    journal = "Phys. Lett. B",
    volume = "117",
    pages = "25--28",
    year = "1982"
}

@article{Blanchet_2000,
    author = "Blanchet, Luc and Faye, Guillaume",
    title = "{Hadamard regularization}",
    eprint = "gr-qc/0004008",
    archivePrefix = "arXiv",
    doi = "10.1063/1.1308506",
    journal = "J. Math. Phys.",
    volume = "41",
    pages = "7675--7714",
    year = "2000"
}

@article{Ellis:1991sp,
    author = "Ellis, G. F. R.",
    title = "{Covariant change of signature in classical relativity}",
    reportNumber = "SISSA-178-91-A",
    doi = "10.1007/BF00756946",
    journal = "Gen. Rel. Grav.",
    volume = "24",
    pages = "1047",
    year = "1992"
}

@article{blanchet2024postnewtoniantheorygravitationalwaves,
    author = "Blanchet, Luc",
    title = "{Post-Newtonian Theory for Gravitational Waves}",
    eprint = "1310.1528",
    archivePrefix = "arXiv",
    primaryClass = "gr-qc",
    doi = "10.12942/lrr-2014-2",
    journal = "Living Rev. Rel.",
    volume = "17",
    pages = "2",
    year = "2014"
}

@article{Chrusciel:2019xuf,
    author = "Chru{\'s}ciel, Piotr T. and Maliborski, Maciej and Yunes, Nicol{\'a}s",
    title = "{Structure of the singular ring in Kerr-like metrics}",
    eprint = "1912.06020",
    archivePrefix = "arXiv",
    primaryClass = "gr-qc",
    doi = "10.1103/PhysRevD.101.104048",
    journal = "Phys. Rev. D",
    volume = "101",
    number = "10",
    pages = "104048",
    year = "2020"
}

@book{Poisson_Will_2014, 
    place={Cambridge}, 
    title={Gravity: Newtonian, Post-Newtonian, Relativistic}, publisher={Cambridge University Press}, author={Poisson, Eric and Will, Clifford M.}, 
    year={2014}
}

@article{Krasnov_2025,
    author = "Krasnov, Kirill and Shaw, Adam",
    title = "{Kerr metric from two commuting complex structures}",
    eprint = "2408.04389",
    archivePrefix = "arXiv",
    primaryClass = "gr-qc",
    doi = "10.1088/1361-6382/adb531",
    journal = "Class. Quant. Grav.",
    volume = "42",
    number = "6",
    pages = "065013",
    year = "2025"
}

@article{66,
    author = "Klinkhamer, F. R.",
    title = "{More on the regularized big bang singularity}",
    eprint = "1907.06547",
    archivePrefix = "arXiv",
    primaryClass = "gr-qc",
    reportNumber = "KA-TP-13-2019",
    doi = "10.1103/PhysRevD.101.064029",
    journal = "Phys. Rev. D",
    volume = "101",
    number = "6",
    pages = "064029",
    year = "2020"
}

@article{67,
    author = "Klinkhamer, F. R. and Wang, Z. L.",
    title = "{Nonsingular bouncing cosmology from general relativity}",
    eprint = "1904.09961",
    archivePrefix = "arXiv",
    primaryClass = "gr-qc",
    reportNumber = "KA-TP-06-2019",
    doi = "10.1103/PhysRevD.100.083534",
    journal = "Phys. Rev. D",
    volume = "100",
    pages = "083534",
    year = "2019"
}

@article{68,
    author = "Battista, Emmanuele",
    title = "{Nonsingular bouncing cosmology in general relativity: physical analysis of the spacetime defect}",
    eprint = "2011.09818",
    archivePrefix = "arXiv",
    primaryClass = "gr-qc",
    reportNumber = "KA-TP-20-2020",
    doi = "10.1088/1361-6382/ac1900",
    journal = "Class. Quant. Grav.",
    volume = "38",
    number = "19",
    pages = "195007",
    year = "2021"
}

@article{69,
    author = "Wang, Z. L.",
    title = "{Regularized big bang singularity: Geodesic congruences}",
    eprint = "2109.04229",
    archivePrefix = "arXiv",
    primaryClass = "gr-qc",
    doi = "10.1103/PhysRevD.104.084093",
    journal = "Phys. Rev. D",
    volume = "104",
    number = "8",
    pages = "084093",
    year = "2021"
}

@article{Magalhaes:2024smm,
    author = "Magalh{\~a}es, Renan B. and Ribeiro, Gabriel P. and Lima Junior, Haroldo C. D. and Olmo, Gonzalo J. and Crispino, Lu{\'\i}s C. B.",
    title = "{Singular space-times with bounded algebraic curvature scalars}",
    eprint = "2401.12779",
    archivePrefix = "arXiv",
    primaryClass = "gr-qc",
    doi = "10.1088/1475-7516/2024/05/114",
    journal = "JCAP",
    volume = "05",
    pages = "114",
    year = "2024"
}

@book{71guenther2017skyrmion, 
address={Karlsruhe}, 
title={Skyrmion spacetime defect, degenerate metric, and negative gravitational mass}, 
publisher={Master Thesis, KIT}, 
author={G\"{u}nther, M.}, 
year={September 2017}
}

@article{Horowitz1990,
    author = "Horowitz, Gary T.",
    title = "{Topology change in classical and quantum gravity}",
    reportNumber = "UCSBTH-90-51",
    doi = "10.1088/0264-9381/8/4/007",
    journal = "Class. Quant. Grav.",
    volume = "8",
    pages = "587--602",
    year = "1991"
}

@article{Klinkhamer_2019,
    author = "Klinkhamer, F. R.",
    title = "{Regularized big bang singularity}",
    eprint = "1903.10450",
    archivePrefix = "arXiv",
    primaryClass = "gr-qc",
    reportNumber = "KA-TP-04-2019",
    doi = "10.1103/PhysRevD.100.023536",
    journal = "Phys. Rev. D",
    volume = "100",
    number = "2",
    pages = "023536",
    year = "2019"
}

@article{Bianchi_2023,
doi = {10.1088/1742-6596/2533/1/012001},
url = {https://doi.org/10.1088/1742-6596/2533/1/012001},
year = {2023},
month = {jun},
publisher = {IOP Publishing},
volume = {2533},
number = {1},
pages = {012001},
author = {Bianchi, Silvia De and Gabbanelli, Luciano},
title = {Re-thinking geometrogenesis: Instantaneity in quantum gravity scenarios},
journal = {Journal of Physics: Conference Series}
}

@article{Nat_rio_2009,
    author = "Natario, Jose",
    title = "{Painleve-Gullstrand Coordinates for the Kerr Solution}",
    eprint = "0805.0206",
    archivePrefix = "arXiv",
    primaryClass = "gr-qc",
    doi = "10.1007/s10714-009-0781-2",
    journal = "Gen. Rel. Grav.",
    volume = "41",
    pages = "2579--2586",
    year = "2009"
}

@article{Doran_2000,
    author = "Doran, Chris",
    title = "{A New form of the Kerr solution}",
    eprint = "gr-qc/9910099",
    archivePrefix = "arXiv",
    doi = "10.1103/PhysRevD.61.067503",
    journal = "Phys. Rev. D",
    volume = "61",
    pages = "067503",
    year = "2000"
}

@misc{valtancoli2023euclideanblackholesspin,
      title={Euclidean black holes and spin connection}, 
      author={P. Valtancoli},
      year={2023},
      eprint={2306.06279},
      archivePrefix={arXiv},
      primaryClass={gr-qc},
      url={https://arxiv.org/abs/2306.06279}, 
}

@article{GravityCollaboration2018,
    author = "Abuter, R. and others",
    collaboration = "GRAVITY",
    title = "{Detection of the gravitational redshift in the orbit of the star S2 near the Galactic centre massive black hole}",
    eprint = "1807.09409",
    archivePrefix = "arXiv",
    primaryClass = "astro-ph.GA",
    doi = "10.1051/0004-6361/201833718",
    journal = "Astron. Astrophys.",
    volume = "615",
    pages = "L15",
    year = "2018"
}

@article{EHT2019I,
    author = "Akiyama, Kazunori and others",
    collaboration = "Event Horizon Telescope",
    title = "{First M87 Event Horizon Telescope Results. I. The Shadow of the Supermassive Black Hole}",
    eprint = "1906.11238",
    archivePrefix = "arXiv",
    primaryClass = "astro-ph.GA",
    doi = "10.3847/2041-8213/ab0ec7",
    journal = "Astrophys. J. Lett.",
    volume = "875",
    pages = "L1",
    year = "2019"
}

@article{EHT2019VI,
    author = "Akiyama, Kazunori and others",
    collaboration = "Event Horizon Telescope",
    title = "{First M87 Event Horizon Telescope Results. VI. The Shadow and Mass of the Central Black Hole}",
    eprint = "1906.11243",
    archivePrefix = "arXiv",
    primaryClass = "astro-ph.GA",
    doi = "10.3847/2041-8213/ab1141",
    journal = "Astrophys. J. Lett.",
    volume = "875",
    number = "1",
    pages = "L6",
    year = "2019"
}

@article{EHT2022SgrA,
    author = "Akiyama, Kazunori and others",
    collaboration = "Event Horizon Telescope",
    title = "{First Sagittarius A* Event Horizon Telescope Results. I. The Shadow of the Supermassive Black Hole in the Center of the Milky Way}",
    eprint = "2311.08680",
    archivePrefix = "arXiv",
    primaryClass = "astro-ph.HE",
    doi = "10.3847/2041-8213/ac6674",
    journal = "Astrophys. J. Lett.",
    volume = "930",
    number = "2",
    pages = "L12",
    year = "2022"
}

@article{Abbott2016,
    author = "Abbott, B. P. and others",
    collaboration = "LIGO Scientific, Virgo",
    title = "{Observation of Gravitational Waves from a Binary Black Hole Merger}",
    eprint = "1602.03837",
    archivePrefix = "arXiv",
    primaryClass = "gr-qc",
    reportNumber = "LIGO-P150914",
    doi = "10.1103/PhysRevLett.116.061102",
    journal = "Phys. Rev. Lett.",
    volume = "116",
    number = "6",
    pages = "061102",
    year = "2016"
}

@misc{finch2013painlevegullstrandtypecoordinatesfivedimensionalmyersperry,
      title={Painlev\'{e}-Gullstrand-type coordinates for the five-dimensional Myers-Perry black hole}, 
      author={Tehani K. Finch},
      year={2013},
      eprint={1401.0181},
      archivePrefix={arXiv},
      primaryClass={gr-qc},
      url={https://arxiv.org/abs/1401.0181}, 
}

@article{Arnowitt:1962hi,
    author = "Arnowitt, Richard L. and Deser, Stanley and Misner, Charles W.",
    title = "{The Dynamics of general relativity}",
    eprint = "gr-qc/0405109",
    archivePrefix = "arXiv",
    doi = "10.1007/s10714-008-0661-1",
    journal = "Gen. Rel. Grav.",
    volume = "40",
    pages = "1997--2027",
    year = "2008"
}

@book{Das2019FieldTheory,
  author    = {Ashok Das},
  title     = {Field Theory: A Path Integral Approach},
  edition   = {3},
  year      = {2019},
  publisher = {World Scientific Publishing Co. Pte Ltd},
  address   = {Singapore},
  isbn      = {978-9811202667}
}

@phdthesis{soto2025modifiedgravityregularblack,
    author = "Pinedo Soto, Jose Abraham",
    title = "{Modified Gravity and Regular Black Hole Models}",
    eprint = "2511.12902",
    archivePrefix = "arXiv",
    primaryClass = "gr-qc",
    doi = "10.7939/83021",
    school = "Alberta U.",
    year = "2025"
}

@article{Murk_2023,
    author = "Murk, Sebastian and Soranidis, Ioannis",
    title = "{Regular black holes and the first law of black hole mechanics}",
    eprint = "2304.05421",
    archivePrefix = "arXiv",
    primaryClass = "gr-qc",
    doi = "10.1103/PhysRevD.108.044002",
    journal = "Phys. Rev. D",
    volume = "108",
    number = "4",
    pages = "044002",
    year = "2023"
}

@article{Lan_2023,
    author = "Lan, Chen and Yang, Hao and Guo, Yang and Miao, Yan-Gang",
    title = "{Regular Black Holes: A Short Topic Review}",
    eprint = "2303.11696",
    archivePrefix = "arXiv",
    primaryClass = "gr-qc",
    doi = "10.1007/s10773-023-05454-1",
    journal = "Int. J. Theor. Phys.",
    volume = "62",
    number = "9",
    pages = "202",
    year = "2023"
}

@article{Bartolo_2025,
    author = "Bartolo, Rossella and Caponio, Erasmo and Germinario, Anna Valeria and S{\'a}nchez, Miguel",
    title = "{Lorentzian-Euclidean black holes and Lorentzian to Riemannian metric transitions}",
    eprint = "2502.14108",
    archivePrefix = "arXiv",
    primaryClass = "gr-qc",
    doi = "10.1103/PhysRevD.111.104058",
    journal = "Phys. Rev. D",
    volume = "111",
    number = "10",
    pages = "104058",
    year = "2025"
}

@article{Hellaby_1997,
    author = "Hellaby, Charles and Sumeruk, Ariel and Ellis, G. F. R.",
    title = "{Classical signature change in the black hole topology}",
    eprint = "gr-qc/9907042",
    archivePrefix = "arXiv",
    doi = "10.1142/S0218271897000133",
    journal = "Int. J. Mod. Phys. D",
    volume = "6",
    pages = "211--238",
    year = "1997"
}

@misc{witten2022notecomplexspacetimemetrics,
      title={A Note On Complex Spacetime Metrics}, 
      author={Edward Witten},
      year={2022},
      eprint={2111.06514},
      archivePrefix={arXiv},
      primaryClass={hep-th},
      url={https://arxiv.org/abs/2111.06514}, 
}

@article{Ma_2003,
    author = "Ma, Zheng Ze",
    title = "{Euler numbers of four-dimensional rotating black holes with the Euclidean signature}",
    eprint = "hep-th/0512127",
    archivePrefix = "arXiv",
    doi = "10.1103/PHYSREVD.67.024027",
    journal = "Phys. Rev. D",
    volume = "67",
    pages = "024027",
    year = "2003"
}

@misc{gourgoulhon200731formalismbasesnumerical,
      title={3+1 Formalism and Bases of Numerical Relativity}, 
      author={Eric Gourgoulhon},
      year={2007},
      eprint={gr-qc/0703035},
      archivePrefix={arXiv},
      primaryClass={gr-qc},
      url={https://arxiv.org/abs/gr-qc/0703035}, 
}

@article{Saueressig:2025ypi,
    author = "Saueressig, Frank and Wang, Jian",
    title = "{Foliated asymptotically safe gravity: Lorentzian signature fluctuations from the Wick rotation}",
    eprint = "2501.03752",
    archivePrefix = "arXiv",
    primaryClass = "hep-th",
    doi = "10.1103/PhysRevD.111.106007",
    journal = "Phys. Rev. D",
    volume = "111",
    number = "10",
    pages = "106007",
    year = "2025"
}

@article{Baldazzi:2018mtl,
    author = "Baldazzi, Alessio and Percacci, Roberto and Skrinjar, Vedran",
    title = "{Wicked metrics}",
    eprint = "1811.03369",
    archivePrefix = "arXiv",
    primaryClass = "gr-qc",
    doi = "10.1088/1361-6382/ab187d",
    journal = "Class. Quant. Grav.",
    volume = "36",
    number = "10",
    pages = "105008",
    year = "2019"
}

@article{Rechenberger:2012dt,
    author = "Rechenberger, Stefan and Saueressig, Frank",
    title = "{A functional renormalization group equation for foliated spacetimes}",
    eprint = "1212.5114",
    archivePrefix = "arXiv",
    primaryClass = "hep-th",
    reportNumber = "MZ-TH-12-56",
    doi = "10.1007/JHEP03(2013)010",
    journal = "JHEP",
    volume = "03",
    pages = "010",
    year = "2013"
}

@INPROCEEDINGS{2005APS..TSS.AB001A,
       author = {{Allen}, Roland},
        title = "{Euclidean, Lorentzian, and Physical Time}",
    booktitle = {APS Texas Sections Spring Meeting Abstracts},
         year = 2005,
       series = {APS Meeting Abstracts},
        month = mar,
          eid = {AB.001},
        pages = {AB.001},
       adsurl = {https://ui.adsabs.harvard.edu/abs/2005APS..TSS.AB001A}
}

@article{Dymnikova:1992ux,
    author = "Dymnikova, I.",
    title = "{Vacuum nonsingular black hole}",
    doi = "10.1007/BF00760226",
    journal = "Gen. Rel. Grav.",
    volume = "24",
    pages = "235--242",
    year = "1992"
}

@book{Esposito:1992xz,
    author = "Esposito, Giampiero",
    title = "{Quantum Gravity, Quantum Cosmology and Lorentzian Geometries}",
    doi = "10.1007/978-3-662-14495-4",
    isbn = "978-3-662-14495-4",
    publisher = "Springer",
    series = "Lecture Notes in Physics Monographs",
    volume = "12",
    year = "1992"
}

@article{Banerjee:2024tap,
    author = "Banerjee, Rudrajit and Niedermaier, Max",
    title = "{Wick rotation in the lapse, admissible complex metrics, and foliation changing diffeomorphisms}",
    eprint = "2406.06047",
    archivePrefix = "arXiv",
    primaryClass = "math-ph",
    doi = "10.1088/1361-6382/adc9ef",
    journal = "Class. Quant. Grav.",
    volume = "42",
    number = "9",
    pages = "095003",
    year = "2025"
}

@article{Janssen:2025vpr,
    author = {Janssen, M. and Chan, C. -k. and Davelaar, J. and Natarajan, I. and Olivares, H. and Ripperda, B. and R{\"o}der, J. and Rynge, M. and Wielgus, M.},
    title = "{Deep learning inference with the Event Horizon Telescope - I. Calibration improvements and a comprehensive synthetic data library}",
    eprint = "2506.13873",
    archivePrefix = "arXiv",
    primaryClass = "astro-ph.IM",
    doi = "10.1051/0004-6361/202553784",
    journal = "Astron. Astrophys.",
    volume = "698",
    pages = "A60",
    year = "2025"
}

@article{EventHorizonTelescope:2025dua,
    author = "Akiyama, Kazunori and others",
    collaboration = "Event Horizon Telescope",
    title = "{The persistent shadow of the supermassive black hole of M87. II. Model comparisons and theoretical interpretations}",
    reportNumber = "FERMILAB-PUB-25-0315-PPD",
    doi = "10.1051/0004-6361/202451296",
    journal = "Astron. Astrophys.",
    volume = "693",
    pages = "A265",
    year = "2025"
}

@article{Delaporte:2022acp,
    author = {Delaporte, H{\'e}lo{\"\i}se and Eichhorn, Astrid and Held, Aaron},
    title = "{Parameterizations of black-hole spacetimes beyond circularity}",
    eprint = "2203.00105",
    archivePrefix = "arXiv",
    primaryClass = "gr-qc",
    doi = "10.1088/1361-6382/ac7027",
    journal = "Class. Quant. Grav.",
    volume = "39",
    number = "13",
    pages = "134002",
    year = "2022"
}

@article{Ghosh:2022gka,
    author = "Ghosh, Rajes and Rahman, Mostafizur and Mishra, Akash K.",
    title = "{Regularized stable Kerr black hole: cosmic censorships, shadow and quasi-normal modes}",
    eprint = "2209.12291",
    archivePrefix = "arXiv",
    primaryClass = "gr-qc",
    doi = "10.1140/epjc/s10052-023-11252-0",
    journal = "Eur. Phys. J. C",
    volume = "83",
    number = "1",
    pages = "91",
    year = "2023"
}

@article{Eichhorn:2021etc,
    author = "Eichhorn, Astrid and Held, Aaron",
    title = "{Image features of spinning regular black holes based on a locality principle}",
    eprint = "2103.07473",
    archivePrefix = "arXiv",
    primaryClass = "gr-qc",
    reportNumber = "Imperial/TP/2021/AH/01",
    doi = "10.1140/epjc/s10052-021-09716-2",
    journal = "Eur. Phys. J. C",
    volume = "81",
    number = "10",
    pages = "933",
    year = "2021"
}

@article{Platania:2019kyx,
    author = "Platania, Alessia",
    title = "{Dynamical renormalization of black-hole spacetimes}",
    eprint = "1903.10411",
    archivePrefix = "arXiv",
    primaryClass = "gr-qc",
    doi = "10.1140/epjc/s10052-019-6990-2",
    journal = "Eur. Phys. J. C",
    volume = "79",
    number = "6",
    pages = "470",
    year = "2019"
}

@book{Bambi2013,
    editor = "Bambi, Cosimo",
    title = "{Regular Black Holes. Towards a New Paradigm of Gravitational Collapse}",
    eprint = "2307.13249",
    archivePrefix = "arXiv",
    primaryClass = "gr-qc",
    doi = "10.1007/978-981-99-1596-5",
    isbn = "978-981-99-1595-8, 978-981-99-1598-9, 978-981-99-1596-5",
    publisher = "Springer",
    series = "Springer Series in Astrophysics and Cosmology",
    year = "2023"
}

@article{Hayward:2005gi,
    author = "Hayward, Sean A.",
    title = "{Formation and evaporation of regular black holes}",
    eprint = "gr-qc/0506126",
    archivePrefix = "arXiv",
    doi = "10.1103/PhysRevLett.96.031103",
    journal = "Phys. Rev. Lett.",
    volume = "96",
    pages = "031103",
    year = "2006"
}

@book{Sakurai:2011zz,
    author = "Sakurai, Jun John and Napolitano, Jim",
    title = "{Modern Quantum Mechanics}",
    edition = "3",
    doi = "10.1017/9781108587280",
    isbn = "978-0-8053-8291-4, 978-1-108-52742-2, 978-1-108-58728-0",
    publisher = "Cambridge University Press",
    series = "Quantum physics, quantum information and quantum computation",
    month = "10",
    year = "2020"
}

@book{Misner:1973prb,
    author = "Misner, Charles W. and Thorne, K. S. and Wheeler, J. A.",
    title = "{Gravitation}",
    isbn = "978-0-7167-0344-0, 978-0-691-17779-3",
    publisher = "W. H. Freeman",
    address = "San Francisco",
    year = "1973"
}

@article{Baines:2020egv,
    author = "Baines, Joshua and Berry, Thomas and Simpson, Alex and Visser, Matt",
    title = "{Unit-lapse versions of the Kerr spacetime}",
    eprint = "2008.03817",
    archivePrefix = "arXiv",
    primaryClass = "gr-qc",
    doi = "10.1088/1361-6382/abd071",
    journal = "Class. Quant. Grav.",
    volume = "38",
    number = "5",
    pages = "055001",
    year = "2021"
}

@article{kerr,
    author = "Kerr, Roy P.",
    title = "{Gravitational field of a spinning mass as an example of algebraically special metrics}",
    doi = "10.1103/PhysRevLett.11.237",
    journal = "Phys. Rev. Lett.",
    volume = "11",
    pages = "237--238",
    year = "1963"
}

@article{Teukolsky:2014vca,
    author = "Teukolsky, Saul A.",
    title = "{The Kerr Metric}",
    eprint = "1410.2130",
    archivePrefix = "arXiv",
    primaryClass = "gr-qc",
    doi = "10.1088/0264-9381/32/12/124006",
    journal = "Class. Quant. Grav.",
    volume = "32",
    number = "12",
    pages = "124006",
    year = "2015"
}

@Misc{gitnotebook,
      author = {{Francesco Carmelo Arturi}},
      title = {{Git Repository LKE solution}},
      url = {{https://github.com/francescocarmeloarturi-svg/Curvature-Tensor-LQE-Kerr-Metric}}, 
      year = 2026,
}

@article{LIGOScientific:2025rid,
    author = "Abac, A. G. and others",
    collaboration = "LIGO Scientific, Virgo, KAGRA",
    title = "{GW250114: Testing Hawking{\textquoteright}s Area Law and the Kerr Nature of Black Holes}",
    eprint = "2509.08054",
    archivePrefix = "arXiv",
    primaryClass = "gr-qc",
    reportNumber = "LIGO-P2500421",
    doi = "10.1103/kw5g-d732",
    journal = "Phys. Rev. Lett.",
    volume = "135",
    number = "11",
    pages = "111403",
    year = "2025"
}

@article{Battista:2026nsx,
    author = "Battista, Emmanuele and Capozziello, Salvatore and Chen, Che-Yu",
    title = "{Shadow signatures and energy accumulation in Lorentzian-Euclidean black holes}",
    eprint = "2601.10806",
    journal = "",
    archivePrefix = "arXiv",
    primaryClass = "gr-qc",
    reportNumber = "RIKEN-iTHEMS-Report-26",
    month = "1",
    year = "2026"
}
\end{document}